%% file: main.tex
\pdfoutput=1
\documentclass[10pt,twocolumn]{article}
\input{macros.tex}
\usepackage{mathptmx}
\usepackage[scaled=0.92]{helvet}
\graphicspath{{./}}
\setcitestyle{super,comma,sort&compress}
\usepackage{sansmath}
\makeatletter
\renewcommand\section{\@startsection{section}{1}{\z@}{-2.2ex \@plus -1ex \@minus -.2ex}{0.9ex}{\normalfont\sffamily\bfseries\large}}
\renewcommand\subsection{\@startsection{subsection}{2}{\z@}{-1.8ex\@plus -1ex \@minus -.2ex}{0.6ex}{\normalfont\sffamily\bfseries\normalsize}}
\renewcommand\paragraph{\@startsection{paragraph}{4}{\z@}{1.2ex \@plus .5ex \@minus .2ex}{-1em}{\normalfont\sffamily\bfseries\small}}
\renewcommand\@biblabel[1]{#1.}
\makeatother
\begin{document}
\twocolumn[{%
\begin{@twocolumnfalse}
{\sffamily\bfseries\LARGE A simple and interpretable parameterization route to more accurate density functionals\par}
\vspace{8pt}
\noindent{\sffamily Giuseppe M.\ J.\ Barca$^{1,*}$, Albert Thie$^{2}$}\\[3pt]
{\footnotesize $^1$Monash Institute of Pharmaceutical Sciences\quad $^2$National Computational Infrastructure\quad $^*$Corresponding author: giuseppe.barca@monash.edu}
\vspace{10pt}

\noindent\begin{minipage}{\textwidth}
\sffamily\bfseries\small
Density functional theory underpins much of computational chemistry, yet even the best hybrid functionals err systematically for recurring chemical environments. Here we show that a density functional correction expanded over atoms, atom pairs and atom triples, built on a partition of the electron density into overlapping atomic contributions, removes about a quarter of the error of one of the most accurate hybrid functionals. Linear in its element-specific coefficients, the functional correction is fitted under exact constraints and applied self-consistently. Applied to \wb{}, the resulting \lamb{} density functional lowers the GMTKN55 weighted mean absolute deviation (WTMAD-2) from \numhlWbCommon{} to \numhlLamCommon~\kcal, to \numhlLamMolDisj~\kcal{} when no training reaction reuses a polyatomic GMTKN55 molecule, and to \numhlLamSkala~\kcal{} under the stricter fragment-level rule of the machine-learned functional Skala, which reaches \numfinSkala~\kcal. The gain is carried mainly by element-pair terms that act as bond corrections, while bond lengths, dipole moments and polarizabilities stay close to those of the parent functional.
\end{minipage}
\vspace{10pt}
\end{@twocolumnfalse}}]

\section*{Introduction}

One of the defining results of density functional theory (DFT) is the existence of a universal functional of the electron density, independent of the external potential~\cite{hohenberg1964,kohn1965}. In practice, the predictive accuracy of Kohn--Sham DFT depends on approximations to the unknown exchange--correlation functional. Progress in the development of these approximations has followed two complementary directions: the introduction of additional electronic ingredients, as formalized by Jacob's ladder, and the development of increasingly flexible mathematical forms for combining them~\cite{perdew2001ladder,becke1997b97}. Modern meta-generalized-gradient approximations (meta-GGAs) and hybrid functionals achieve remarkable accuracy~\cite{sun2015scan,mardirossian2016}. Nevertheless, even some of the most accurate approximations exhibit substantial variations in performance across thermochemistry, reaction barriers and non-covalent interactions, and fundamental difficulties remain in the description of charge delocalization and static correlation~\cite{goerigk2017,cohen2008science}.

The physical complexity underlying these approximations can be appreciated from the exact expression for the exchange--correlation energy in terms of the coupling-constant-averaged exchange--correlation hole~\cite{harris1974,langreth1975,gunnarsson1976},
\begin{equation}
E_{\mathrm{xc}}=\frac{1}{2}\int \rho(\mathbf r)\int
\frac{\overline h_{\mathrm{xc}}(\mathbf r,\mathbf r')}{|\mathbf r-\mathbf r'|}\,d\mathbf r'\,d\mathbf r,
\label{eq:intro_xc_hole}
\end{equation}
where $\overline h_{\mathrm{xc}}(\mathbf r,\mathbf r')$ describes the change in the conditional electron density at $\mathbf r'$ arising from the presence of an electron at $\mathbf r$, relative to the unconditioned electron density and averaged over the adiabatic connection at fixed density. The exchange hole of a Kohn--Sham determinant alone, $-|D_\sigma(\mathbf r,\mathbf r')|^2/\rho_\sigma(\mathbf r)$, where $D_\sigma$ is the one-particle density matrix of spin $\sigma$~\cite{gunnarsson1976,becke1989br}, can vary substantially in shape and spatial extent as the reference electron moves through a molecule. Coulomb correlation further modifies this hole in a manner that depends on the chemical environment. For example, Schipper, Gritsenko and Baerends found that the correlation hole largely preserves the plateau of the exchange-hole potential in the bonding regions of Li$_2$ and N$_2$ but modifies it appreciably in F$_2$, identifying distinct spatial patterns of error in approximate exchange and correlation energy densities across these molecules~\cite{gritsenko1997,schipper1998}. Left--right correlation in stretched H$_2$ provides another example of the strong dependence of the exchange--correlation hole on the bonding environment~\cite{baerends2001h2}. An accurate exchange--correlation approximation must therefore accommodate considerable variation in the spatial structure and relative importance of exchange and correlation across different chemical environments.

Unlike correlation, Kohn--Sham exact exchange can be evaluated explicitly from the occupied orbitals. For systems in which the occupied and unoccupied electronic states remain separated by a finite energy gap as the system size increases, the exponential decay of the one-particle density matrix can be exploited to achieve asymptotically $\mathcal O(N)$ construction of the exchange matrix in spatially localized representations, at controlled numerical accuracy~\cite{benzi2013decay,schwegler1996exchange,schwegler1997fock,ochsenfeld1998link}. Recent advances in GPU-accelerated integral-direct and grid-based exchange algorithms~\cite{palethorpe2024exess,hohenstein2026gridk,cuestgridk} further challenge the notion that avoiding exact exchange is a prerequisite for computationally scalable density functional theory. These developments strengthen the case for retaining explicitly computable non-local contributions to the exchange--correlation energy while improving the approximate functional components that accompany them.

A fundamental limitation of semilocal density-functional approximations arises from the information available to describe the electronic environment. A semilocal exchange--correlation functional, or the semilocal component of a hybrid functional, can be expressed in the general form
\begin{equation}
F=\int f\bigl(\mathbf d(\mathbf r)\bigr)\,d\mathbf r,
\label{eq:intro_semilocal}
\end{equation}
where $\mathbf d(\mathbf r)$ denotes a set of electronic descriptors evaluated at position $\mathbf r$, for example the spin densities, their gradients and the kinetic-energy densities~\cite{sun2015scan,mardirossian2015b97mv,mardirossian2016}, and $f$ is the corresponding energy-density function. The same function $f$ is applied throughout the system. Consequently, two spatial regions characterized by identical descriptor values are assigned identical energy densities, even if they belong to chemically distinct environments. More generally, two systems with identical joint distributions of descriptor values over spatial volume yield the same value of $F$ for any choice of $f$. Increasing the flexibility of the functional form, whether through additional analytical terms or an arbitrarily expressive neural network, cannot distinguish environments that are indistinguishable within the chosen representation. Although this limitation does not apply to explicitly non-local components such as orbital exchange or VV10 correlation, it highlights two distinct routes to improving semilocal approximations: increasing the flexibility of the mathematical expression and enriching the information on which it operates.

There is considerable evidence that the errors of density-functional approximations depend systematically on the chemical environments present in a molecule. Errors in alkane energetics accumulate with molecular size~\cite{wodrich2006alkanes} and have been associated with recurring 1,3-interactions between methylene groups~\cite{johnson2012alkanes}. The success of homodesmotic reaction schemes similarly reflects the cancellation of systematic errors between chemically equivalent environments~\cite{wheeler2009homodesmotic}. More explicitly, Friesner and co-workers demonstrated that empirical corrections associated with particular bonds, neighboring bonds and radical environments could reduce the mean absolute deviation of B3LYP for the atomization energies of the G3 set from 4.8 to 0.8~\kcal{} using only 22 parameters~\cite{friesner2006loc,friesner2010cloc}. These observations suggest that a significant component of the error of a density functional may be associated with recurring chemical environments. Whether this systematic behavior can be exploited to improve modern, substantially more accurate hybrid functionals remains an open question.

Recent developments in machine-learned density functionals further emphasize the importance of the representation of electronic environments. DM21 combines a neural local-hybrid expression with orbital-dependent information and fractional-electron constraints~\cite{kirkpatrick2021dm21}; Skala learns non-local representations through interactions between grid points and atom-centered features at semilocal computational cost~\cite{luise2025skala}; and CIDER, NeuralXC and DeePKS incorporate non-local or atom-centered descriptors of the electron density~\cite{bystrom2022cider,dick2020,chen2021deepks}. Greater representational richness need not, however, require a highly nonlinear parameterization. The functional \wb{}, for example, achieves remarkable accuracy with only twelve fitted coefficients~\cite{mardirossian2016}, whereas recent neural functionals employ hundreds of thousands of parameters and, in the case of Skala, hundreds of thousands of high-accuracy energy differences~\cite{kirkpatrick2021dm21,luise2025skala}. Developing a physically structured representation of chemical environments within an analytical functional form offers an alternative route to increasing the descriptive power of density-functional approximations, potentially improving data efficiency and interpretability while facilitating the explicit enforcement of exact conditions~\cite{kirkpatrick2021dm21,bystrom2022cider,dick2021constrained}.

A particularly direct way of enriching this representation is to incorporate explicit information about the nuclear framework. For exact all-electron densities, the identities and positions of the nuclei are encoded in the electron density through its cusps~\cite{kato1957,steiner1963}. However, this information is not necessarily accessible through conventional semilocal descriptors, and the cusp argument does not apply to approximate densities represented in finite Gaussian bases or obtained using effective core potentials. Incorporating the nuclear framework explicitly, as in atom-centered approaches such as NeuralXC~\cite{dick2020}, provides an alternative means of distinguishing chemical environments, albeit at the expense of formal universality: the resulting approximation depends explicitly on the nuclei as well as on the electronic density. The question is therefore whether this additional information can be exploited systematically to construct more accurate and transferable approximations while retaining the mathematical simplicity of conventional analytical functionals.

Here we introduce the semi-Local Atomic Many-Body Density Approximation (LAMBDA), a general framework for constructing chemically resolved corrections to existing density functionals. Building on stockholder partitioning~\cite{hirshfeld1977} and the inclusion--exclusion expansion of density-functional energies~\cite{gill2025polyhedron,gill2025bounds}, we partition the molecular electron density into overlapping atomic subdensities and construct a semilocal correction as a sum of increments associated with individual atoms and groups of atoms. Rather than using this expansion to decompose a prescribed density functional, we exploit it to construct a new approximation in which the coefficients of a common analytical functional form depend on the elemental composition of the atomic groups. Chemical identity thus enters explicitly through the parameterization, while variations in bonding and electronic structure are captured through the underlying subdensities. Different C--O bonds, for example, share the same element-pair coefficients but receive different corrections according to their electronic environments. The resulting correction is linear in its coefficients at fixed electronic densities, allowing selected exact conditions to be imposed directly during parameterization, and admits self-consistent calculations through analytical functional derivatives. We demonstrate this approach by constructing a correction to the range-separated hybrid functional \wb{}~\cite{mardirossian2016}, retaining increments up to three atoms to obtain the functional \lambthree{}, abbreviated here as \lamb{}, and investigate its accuracy, transferability and the quality of its self-consistent electronic densities.

\section*{Results}
\subsection*{The LAMBDA correction}

\begin{figure*}[h]
\centering
\includegraphics[width=0.94\textwidth]{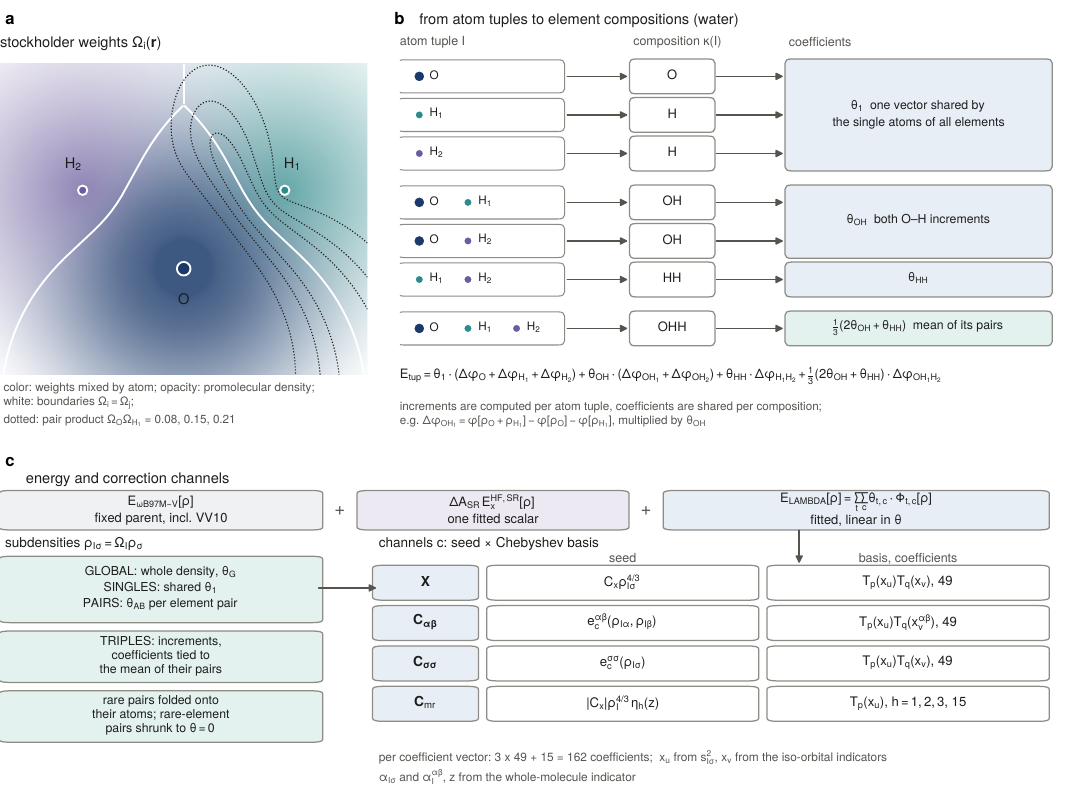}
\caption{\textbf{The LAMBDA correction.} \textbf{a}, Stockholder weights $\Omega_i$ of the atoms of a water molecule, constructed from fixed Slater-type promolecular densities. The color mixes the atom colors with the weights $\Omega_i$, its opacity follows the promolecular density, white lines are the boundaries where two atoms have equal weight, and dotted lines are contours of the pair product $\Omega_\mathrm O\Omega_{\mathrm H_1}$, where the O--H$_1$ pair increment acts. \textbf{b}, From atom tuples to element compositions. Every atom, pair and triple of the molecule is an atom tuple with its own feature increment $\Delta\bm\varphi_I$, computed on its subdensities; the increment is multiplied by the coefficients of its element composition. The three single atoms share $\bm\theta_1$ whatever their element, the two O--H pairs share $\bm\theta_\mathrm{OH}$, and the triple carries the mean of the coefficients of its pairs. \textbf{c}, The energy is the \wb{} energy plus a fitted change of the short-range exact-exchange fraction plus the correction $\Ecorr$, which is linear in its coefficients. Every coefficient vector multiplies the same four channels, each a seed energy density times a Chebyshev basis, 162 coefficients in all; the correction has one vector for the whole density, one shared by all single atoms and one per element pair.}
\label{fig:schematic}
\end{figure*}

LAMBDA introduces chemical resolution into the parameterization of a density functional by combining a partition of the molecular electron density with a many-body expansion of functional energies. Figure~\ref{fig:schematic} gives a graphical overview of the approach. Following the stockholder approach~\cite{hirshfeld1977}, we associate each atom $i$ with a position-dependent weight $\Omega_i(\mathbf r)$, constructed from fixed Slater-type promolecular densities. These weights define overlapping atomic subdensities,
\begin{equation}
\rho_i(\mathbf r)=\Omega_i(\mathbf r)\rho(\mathbf r),\qquad \sum_i\rho_i(\mathbf r)=\rho(\mathbf r),
\label{eq:partitionR}
\end{equation}
which are localized around their respective nuclei and retain information about the molecular electronic structure; Figure~\ref{fig:schematic}a shows them for a water molecule.

Given such a partition, Gill and co-workers~\cite{gill2025polyhedron,gill2025bounds} showed that a density functional $F$ satisfying $F[0]=0$ can be written exactly as
\begin{equation}
F[\rho]=\sum_i F_i+\sum_{i<j}F_{ij}+\sum_{i<j<k}F_{ijk}+\cdots,
\label{eq:pie}
\end{equation}
where the increments are defined by inclusion--exclusion. For example, $F_i=F[\rho_i]$ and $F_{ij}=F[\rho_i+\rho_j]-F[\rho_i]-F[\rho_j]$. The pair increment measures the non-additivity of the functional with respect to the two atomic subdensities. For a semilocal functional, pair and higher-order increments are associated with regions of subdensity overlap and vanish as their constituent atoms separate. All increments are evaluated from a single molecular electronic structure, rather than from separate calculations on molecular fragments.

Rather than using this expansion to evaluate a prescribed functional, we use it to construct a correction to an existing one. We start from a semilocal functional of the form
\begin{equation}
G[\rho;\bm\theta]=\bm\theta\cdot\bm\varphi[\rho],
\label{eq:gform}
\end{equation}
where $\bm\varphi[\rho]$ is a vector of integrated, density-dependent basis functions and $\bm\theta$ is the corresponding vector of coefficients. The basis comprises B97M-type enhancement-factor expansions~\cite{becke1997b97,mardirossian2015b97mv} for exchange, opposite-spin and same-spin correlation, together with an additional medium-range channel $C_\mathrm{mr}$ modulated by a molecular iso-orbital indicator. Each coefficient vector has 162 components.

The complete inclusion--exclusion expansion of $G$ with a common coefficient vector would simply recover $G[\rho;\bm\theta]$. In LAMBDA, we instead allow the coefficients of each increment to depend on the elements of the atoms involved. For a pair of atoms $i$ and $j$ of elements $A$ and $B$, the increment is
\begin{equation}
\begin{aligned}
\Delta G_{ij}&=\bm\theta_{AB}\cdot\Delta\bm\varphi_{ij},\\
\Delta\bm\varphi_{ij}&=\bm\varphi[\rho_i+\rho_j]-\bm\varphi[\rho_i]-\bm\varphi[\rho_j].
\end{aligned}
\label{eq:pairinc}
\end{equation}
\begin{table*}[t]
\centering
\caption{\textbf{Training, validation and test data.} Training data are fitted. Validation data are not fitted: they are held out to choose the hyper-parameters and fit options, or only to check transfer. Test data enter no fit. GSCDB137 training reactions come from \numdsRouteAllSubsets{} GSCDB137 subsets other than the GMTKN55 subsets, without any reaction that matches a GMTKN55 reaction (Methods). Categories: 1, thermochemistry; 2, large systems and isomerizations; 3, barrier heights; 4, intermolecular non-covalent interactions; 5, intramolecular non-covalent interactions and conformers.}
\label{tab:data}
\small
\begin{tabular}{@{}p{0.30\textwidth}rrp{0.50\textwidth}@{}}
\toprule
set & subsets & entries & notes \\
\midrule
\multicolumn{4}{@{}l}{\textit{Training: fitted}}\\
GSCDB137 reactions & \numdsRouteAllSubsets & \numdsRouteAllUsed & of \numdsRouteAllBefore: \numdsRouteAllRemoved{} that match a GMTKN55 reaction are removed, the rest with a molecule of 30 or more atoms are not used; categories 1--5: \numdsTrainByCategoryOne, \numdsTrainByCategoryTwo, \numdsTrainByCategoryThree, \numdsTrainByCategoryFour, \numdsTrainByCategoryFive \\
REL500 training records & 5 sources & \numdsRelTrain & conformer and isomer energies, \numdsRelTrainFamilies{} families \\
MSR-ACC/TAE25 atomization energies & 1 & \numfitMSRRows & no GMTKN55 bond graph, no Li; \numfitMSRRandRows{} drawn at random, \numfitMSRRefillRows{} chosen to restore support (Methods); category 1 \\
GDB9-W1-F12 atomization energies & 1 & \numfitGdbRows & no covalent GMTKN55 fragment; category 1 \\
SH250x10 interaction energies & 1 & \numfitExtShRows & \numfitExtShGroups{} complexes, 10 points each; category 4 \\
NCIAtlas interaction energies & 4 & \numfitExtNciaRows & \numfitExtNciaGroups{} complexes chosen to restore support (Methods); category 4 \\
MALTOSE223 conformer energies & 1 & \numfitExtMalRows & $\alpha$-maltose; category 5 \\
fitted in total & & \numfitN & after a data screen (\numfitHygiene{} GSCDB137/REL500 reactions removed) and \numfitNoDensity{} reactions without a usable density; including \numancRows{} absolute atomic energies \\
\midrule
\multicolumn{4}{@{}l}{\textit{Validation: not fitted, used for choices or checks}}\\
GSCDB137, 5 grouped splits & & & whole training subsets, about 15\% of the GSCDB137 training reactions, held out in turn to choose $\delta_H$ and $\lambda_0$; the final model is fitted on all \\
GSCDB137, 3 random splits & & \numvalSplitN & 15\% of every training subset held out in turn to choose the other fit options; the final model is fitted on all \\
REL500 validation records & 4 sources & \numdsRelVal & \numdsRelValFamilies{} families, none in training; used in the choice of fit options \\
SH250x10 held-out complexes & 1 & \numdsExtShVal & \numdsExtShValGroups{} complexes, none in training; check only \\
MALTOSE223 held-out conformers & 1 & \numdsExtMalVal & none in training; check only \\
MSR-ACC/TAE25 held-out molecules & 1 & \numdsMSRRefillVal & unselected candidates, none in training; check only \\
GDB9-W1-F12 held-out molecules & 1 & \numdsGdbVal & none in training; check only \\
NCIAtlas held-out complexes & 4 & \numdsExtNciaVal & unselected candidates, none in training; check only \\
\midrule
\multicolumn{4}{@{}l}{\textit{Test: no fit}}\\
GMTKN55 & 55 & 1505 & categories 1--5: \numdsTestByCategoryOne, \numdsTestByCategoryTwo, \numdsTestByCategoryThree, \numdsTestByCategoryFour, \numdsTestByCategoryFive; up to \numdsTestMaxAtoms{} atoms \\
MSR-ACC/TAE25 held-out test & 1 & \numlockN & atomization energies, none in training \\
Dip146 dipole components & 1 & 190 & 145 neutral molecules, aug-pc-3 \\
Pol130 polarizability components & 1 & 296 & 130 molecules, aug-pc-3 \\
\bottomrule
\end{tabular}
\end{table*}

Here and below, evaluating $\bm\varphi$ on a subdensity denotes the use of the corresponding partitioned molecular electronic ingredients. Crucially, the same pair coefficients multiply all three terms, preserving the locality of the increment. All pairs of a given elemental composition share the same coefficients, but their feature increments depend on their respective electronic environments, as Figure~\ref{fig:schematic}b illustrates for water. Thus, the C--O pair in methanol and that in formaldehyde share one coefficient vector but can yield different corrections, without requiring the identification of bonds or bond orders.

In the present implementation, we retain increments up to three atoms and add a global semilocal term evaluated on the complete molecular density. The correction is therefore
\begin{equation}
\begin{aligned}
\Ecorr={}&G[\rho;\bm\theta_G]+E_\mathrm{tup},\\
E_\mathrm{tup}={}&\sum_i\Delta G_i+\sum_{i<j}\Delta G_{ij}
+\sum_{i<j<k}\Delta G_{ijk},
\end{aligned}
\label{eq:lambdaexp}
\end{equation}
where $\Delta G_i$ and $\Delta G_{ijk}$ are the corresponding single-atom and triple increments. To control the number of fitted parameters, all single atoms, whatever their element, share one coefficient vector, element pairs occurring in at least five training molecules have their own vectors, and the remaining pairs use the shared single-atom coefficients. Each triple uses the mean of the coefficient vectors of its three constituent pairs. Element-specific parameterization therefore enters only at the pair level, although the correction includes three-body contributions. The independently fitted coefficients comprise a global block, a shared single-atom block and the element-pair blocks.

\begin{figure*}[tbp]
\centering
\includegraphics[width=\textwidth]{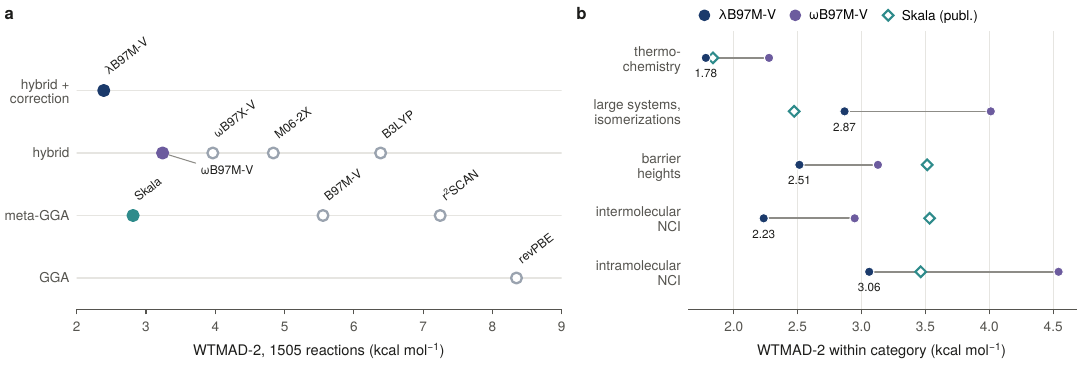}
\caption{\textbf{Accuracy on GMTKN55.} \textbf{a}, WTMAD-2 on all \numhlN{} reactions, arranged by rung of Jacob's ladder: \lamb{} (dark blue) and \wb{} (purple) on their own densities, Skala (teal) and the other functionals of the Skala benchmark (open circles). Published functionals are evaluated from their published subset mean absolute deviations~\cite{luise2025skala} with the weights of equation~\eqref{eq:wtmad}. \textbf{b}, WTMAD-2 within each category for \lamb{} and \wb{}, joined by a line, and for Skala; the value of \lamb{} is printed below its marker.}
\label{fig:accuracy}
\end{figure*}

We apply LAMBDA to the range-separated hybrid \wb{}~\cite{mardirossian2016}, giving the total energy shown schematically in Figure~\ref{fig:schematic}c,
\begin{equation}
E_{\lambda{}\text{B97M-V}}=\EWB+\dASR\,\Ex+\Ecorr ,
\label{eq:energy}
\end{equation}
where $\EWB$ is the total energy from the parent functional with its published parameters, and $\Ex$ is the short-range exact-exchange energy, whose coefficient is modified by the fitted scalar $\dASR$. Setting all adjustable coefficients to zero recovers the parent functional. At fixed orbitals, both added terms are linear in their coefficients, allowing parameterization by regularized least squares subject to linear equality constraints. In particular, the global semilocal correction vanishes for a uniform electron gas, and the same-spin correlation channel vanishes in the one-orbital limit of the corresponding spin density. Since the stockholder weights depend on the nuclear framework but not on the molecular density, the correction admits analytical functional derivatives at fixed nuclei, although it is not formally universal. Parameterization alternates between fitting at fixed orbitals and updating the electronic structure through self-consistent calculations. The detailed functional form, constraints and computational procedures are given in Methods.

\subsection*{Accuracy on GMTKN55}

\begin{table*}[t]
\centering
\caption{\textbf{WTMAD-2 by GMTKN55 category}, kcal\,mol$^{-1}$, on all 1505 reactions. A category value is $\sum_s w_s n_s\mathrm{MAD}_s/\sum_s n_s$ over its subsets, with $n_s$ the number of reactions of subset $s$; NCI, non-covalent interactions; $n$, number of reactions. For the seven published functionals, all with the Skala protocol, $\mathrm{MAD}_s$ is the published mean absolute deviation~\cite{luise2025skala}, and the last row reproduces their published WTMAD-2 values to 0.01~kcal\,mol$^{-1}$; for \wb{} of this work and \lamb{} it is the mean absolute deviation on their own self-consistent densities. The lowest value of each row is in bold; the shaded column is \lamb{}.}
\label{tab:categories}
\footnotesize
\setlength{\tabcolsep}{1.85pt}
\begin{tabular}{@{}lr*{9}{r}@{}}
\toprule
 & & GGA & \multicolumn{3}{c}{meta-GGA} & \multicolumn{3}{c}{hybrid} & \multicolumn{2}{c@{}}{this work} \\
\cmidrule(lr){3-3}\cmidrule(lr){4-6}\cmidrule(lr){7-9}\cmidrule(l){10-11}
category & $n$ & revPBE & r$^2$SCAN & B97M-V & Skala & B3LYP & M06-2X & $\omega$B97X-V & \wb{} & \lamb{} \\
\midrule
\input{table_categories.tex} 
\bottomrule
\end{tabular}
\end{table*}

\lamb{} is fitted to a subset of GSCDB137 reactions~\cite{liang2025gscdb} that are not GMTKN55 reactions, to REL500, relative conformer and isomer energies with coupled-cluster references assembled for this work, to atomization energies of MSR-ACC/TAE25~\cite{msracc2025} and GDB9-W1-F12~\cite{karton2025gdb9}, and to external benchmark sets that refill chemistry thinned out by the exclusions, the $\sigma$-hole complexes of SH250x10~\cite{kriz2022sh250}, non-covalent complexes of the Non-Covalent Interactions Atlas (NCIAtlas)~\cite{rezac2020hb300spx,kriz2021r739,rezac2022d1200} and the maltose conformers of MALTOSE223~\cite{marianski2016maltose}. Table~\ref{tab:data} summarizes these data, which are described under \meth{sec:datasets}.

The functional is tested on GMTKN55~\cite{goerigk2017} with the weighted mean absolute deviation WTMAD-2 (equation~\eqref{eq:wtmad}) on its own self-consistent densities, and \wb{} is evaluated in this work on its own density on the same reactions. On all \numhlN{} reactions, \lamb{} reaches a WTMAD-2 of \numhlLamCommon~\kcal{} against \numhlWbCommon~\kcal{} for \wb{}, a reduction of \numhlRed~\kcal{} or \numhlRedPct\%. This reduction is many times larger than both the statistical uncertainty due to the finite number of test reactions and the change in WTMAD-2 when the model is refitted on different subsets of its training data, as detailed in Supplementary Sections~S6.1 and~S8.

The training rule removes every training reaction that matches a GMTKN55 reaction, under any name and with every interatomic distance within 0.3~\AA{}, but keeps training reactions that only share a molecule with GMTKN55. Under a stricter training rule, which also excludes every
reaction containing a GMTKN55 molecule of more than two
atoms at its GMTKN55 geometry, \numcovMdRemoved{} of the \numfitN{} training energies are removed. The refitted functional achieves a WTMAD-2 of \numhlLamMolDisj~\kcal, a reduction of \numhlRedPctMolDisj\% relative to \wb{} (Supplementary Section~S8); both rules are reported throughout. On the base training data (Methods), without the external sets, GDB9-W1-F12 and the support-restoring MSR-ACC molecules, the same recipe reaches \numhlNoExt~\kcal{} under the same-reaction rule and \numhlNoExtMolDisj~\kcal{} under the molecule-disjoint rule, on \numhlNoExtN{} of the reactions (Supplementary Section~S6.1). On the parts of SH250x10 and MALTOSE223 held out from training, the final model has a mean absolute error of \numextvalLamSh~\kcal{} for the SH250x10 complexes (molecule-disjoint refit \numextvalLamShMolDisj~\kcal), against \numextvalWbSh~\kcal{} for \wb{}, and \numextvalLamMal~\kcal{} for the maltose conformers (\numextvalLamMalMolDisj~\kcal), against \numextvalWbMal~\kcal.

\begin{figure*}[tbp]
\centering
\includegraphics[width=\textwidth]{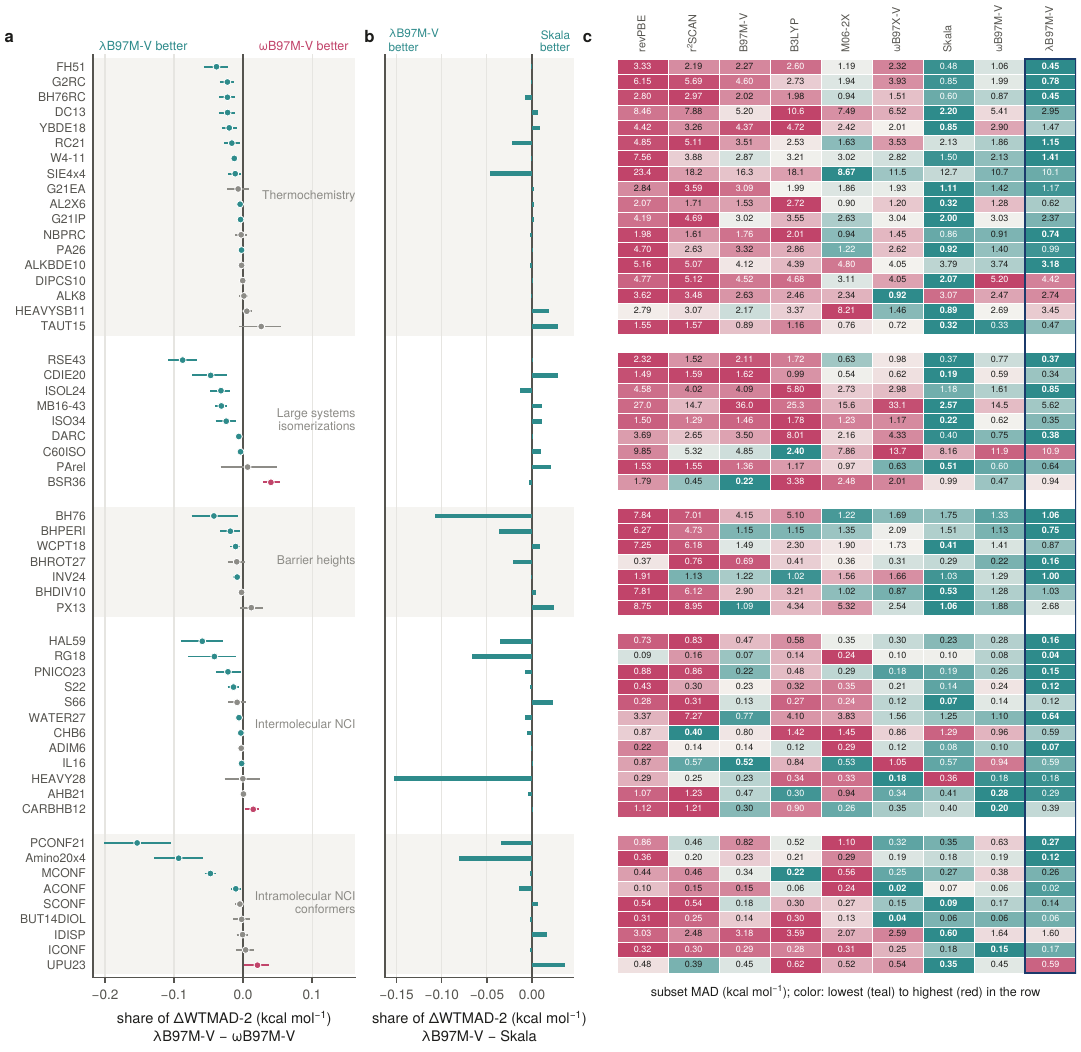}
\caption{\textbf{Every GMTKN55 subset.} \textbf{a}, Contribution of each subset to the WTMAD-2 difference between \lamb{} and own-density \wb{}, $w_s\sum_{n\in s}(|\Delta E_n^{\lambda\mathrm{B97M\text{-}V}}|-|\Delta E_n^{\omega\mathrm{B97M\text{-}V}}|)/N$ over all $N=\numsubsetCommonN{}$ reactions, with paired bootstrap 95\% intervals over the reactions of the subset: teal, interval below zero; red, above zero; gray, containing zero. Subsets are grouped by category and sorted within it. \textbf{b}, Contribution of each subset to the WTMAD-2 difference between \lamb{} and Skala, $w_sn_s(\mathrm{MAD}_s^{\lambda\mathrm{B97M\text{-}V}}-\mathrm{MAD}_s^\mathrm{Skala})/N$ with the published subset MADs of Skala; no interval is available because the per-reaction errors of Skala are not published. Negative values favor \lamb{} in both panels. \textbf{c}, Mean absolute deviation of each subset, \kcal: published values for the seven other functionals of the Skala benchmark~\cite{luise2025skala}, and own-density \wb{} and \lamb{} (outlined). The color of each cell gives its position between the lowest (teal) and highest (red) value of its row on a logarithmic scale, and the lowest value of each row is in bold.}
\label{fig:subsets}
\end{figure*}

Both rules keep training molecules that share covalent fragments with GMTKN55 molecules. The fragment-level rule used for Skala~\cite{luise2025skala} removes, in addition, every training molecule of more than two atoms that contains a covalent fragment whose bond graph is that of a GMTKN55 fragment, and every non-covalent training reaction whose bond graphs are those of a GMTKN55 reaction; it removes \numfitSkalaRemoved{} of the \numfitN{} training energies. Refitted on the remaining data with the same recipe, the functional reaches a WTMAD-2 of \numhlLamSkala~\kcal{} [\numhlLamSkalaLo, \numhlLamSkalaHi], \numhlRedPctSkala\% below \wb{} (\numhlSkalaVsWbDiff~\kcal{} [\numhlSkalaVsWbLo, \numhlSkalaVsWbHi]) and below the \numfinSkala~\kcal{} of Skala, which was trained under this rule. Since this rule removes whole classes of chemistry from the training data, among them every noble-gas complex, the training data include molecules and complexes chosen to restore it (\meth{sec:datasets}), under all three rules (Supplementary Section~S8).

On all \numhlN{} reactions Skala has a WTMAD-2 of \numfinSkala~\kcal{} formed from its published subset errors (2.80~\kcal{} as published). Figure~\ref{fig:accuracy}a places \lamb{} and \wb{} among the functionals of the Skala benchmark on Jacob's ladder, and Table~\ref{tab:categories} and Figure~\ref{fig:accuracy}b break the comparison down by category. This comparison spans cost classes and training regimes: \lamb{} is a range-separated hybrid with VV10 nonlocal correlation plus a semilocal correction, fitted to about twenty thousand reaction and atomization energies; Skala has semilocal cost, uses D3 dispersion and was fitted to of the order of $10^5$ reaction energies; and \wb{} was itself parameterized on a database that shares many subsets with GMTKN55~\cite{mardirossian2016}. Double hybrids, which add perturbative correlation at higher cost, reach lower errors on the full GMTKN55, 2.19~\kcal{} for $\omega$B97M(2)~\cite{mardirossian2018wb97m2,santra2019revdsd}. \lamb{} has the smaller error for \numecdfFracBetter\% of the \numecdfN{} reactions, and the median weighted error falls from \numecdfMedWb{} to \numecdfMedLam~\kcal. Relative to \wb{} it lowers the error of every category; relative to Skala it is more accurate for barrier heights and for inter- and intramolecular non-covalent interactions, comparable for thermochemistry and less accurate for large-system reaction energies and isomerizations. \lamb{} is clearly more accurate than own-density \wb{} on \numsubsetSigBetter{} subsets and clearly less accurate on \numsubsetSigWorse, as Figure~\ref{fig:subsets}a shows subset by subset, with the corresponding comparison with Skala in Figure~\ref{fig:subsets}b; the largest gains come from \numgainTopList, and the losses, \numlossCost~\kcal{} of WTMAD-2 over \numlossN{} subsets, are largest for \numlossTopList{} and, relatively, for HEAVYSB11, as detailed in Supplementary Section~S7. The atomization energies of W4-11 have a mean absolute deviation of \nummadSubWFourLam~\kcal{} against \nummadSubWFourWb~\kcal{} for \wb{} and \nummadSubWFourSkala~\kcal{} for Skala; Figure~\ref{fig:subsets}c lists the errors of every subset. On \numlockN{} MSR-ACC/TAE25 atomization energies not used in any fit or choice the mean absolute deviation is \numlockMAELam~\kcal{} against \numlockMAEWb~\kcal{} for \wb{}, a test of transfer within the distribution of the training atomization energies rather than to new chemistry (Supplementary Table~S16).

\begin{figure*}[tbp]
\centering
\includegraphics[width=\textwidth]{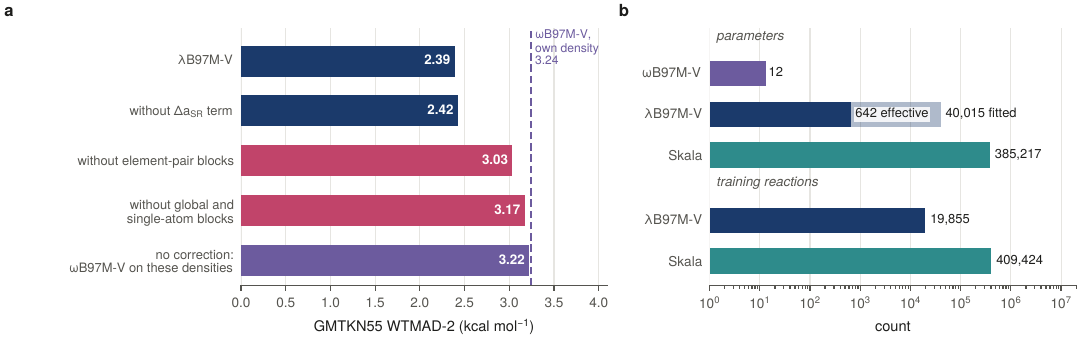}
\caption{\textbf{Where the gain comes from and the size of the model.} \textbf{a}, GMTKN55 WTMAD-2 on all \numhlN{} reactions of \lamb{} with parts of its correction removed, at fixed coefficients on the self-consistent densities of \lamb{}, without refitting. The element-pair blocks include the triples, whose coefficients are means of pair coefficients; the global and single-atom blocks are removed together because their contributions are large and of opposite sign. The bottom bar is \wb{} evaluated on the same densities; dashed line, \wb{} on its own densities. \textbf{b}, Number of parameters and of training reactions, logarithmic axis: the twelve fitted linear coefficients of \wb{}~\cite{mardirossian2016}; the fitted coefficients of \lamb{} (light) and its effective number of parameters (dark), the trace of the hat matrix (global block \numtrHGlobal, single-atom \numtrHSingles, element pairs \numtrHPairs, $\dASR$ \numtrHExtra), to which the ridge towards \wb{} reduces them; and the network parameters and training reactions of Skala~\cite{luise2025skala}. The counts of \wb{} and Skala are nominal and that of \lamb{} is given both ways, so the panel compares orders of magnitude only.}
\label{fig:elements}
\end{figure*}

\paragraph{Fit to the training data.} On the \numtrN{} fitted training energies, evaluated on the fit densities, the mean absolute error falls from \numtrMADWb~\kcal{} for \wb{} to \numtrMADLam~\kcal{} for \lamb{} (\numtrMADWbMolDisj{} to \numtrMADLamMolDisj~\kcal{} on the \numtrNMolDisj{} energies of the molecule-disjoint refit; Supplementary Table~S7): from \numtrGscdbWb{} to \numtrGscdbLam~\kcal{} for the \numtrGscdbN{} GSCDB reactions, from \numtrRelWb{} to \numtrRelLam~\kcal{} for the \numtrRelN{} REL500 records and from \numtrMsrWb{} to \numtrMsrLam~\kcal{} for the \numtrMsrN{} MSR-ACC atomization energies. The fit lowers the error in every category of the GSCDB training reactions. On reactions held out from the fit, three random splits of 15\% of the reactions of every training subset with \numtrValN{} held-out reactions each, the category-weighted validation error after trimming the 10\% largest residuals is \numtrValLam~\kcal{} against \numtrValWb~\kcal{} for \wb{} on the same reactions, so the gain carries over to held-out reactions of the training distribution. \lamb{} has a larger training error than \wb{} on \numtrSubWorse{} of the \numtrSubN{} GSCDB training subsets with at least five reactions. The largest is P34AE, the atomization energies of molecules of Ga, As, Br, Sn and I, where the mean absolute error rises from \numtrPAEWb{} to \numtrPAELam~\kcal; all \numtrPAEN{} of its reactions carry small fit weights that the robust loss reduces further, and the same chemistry is where \lamb{} falls behind \wb{} on GMTKN55, in HEAVYSB11.

\begin{figure*}[tbp]
\centering
\includegraphics[width=0.47\textwidth]{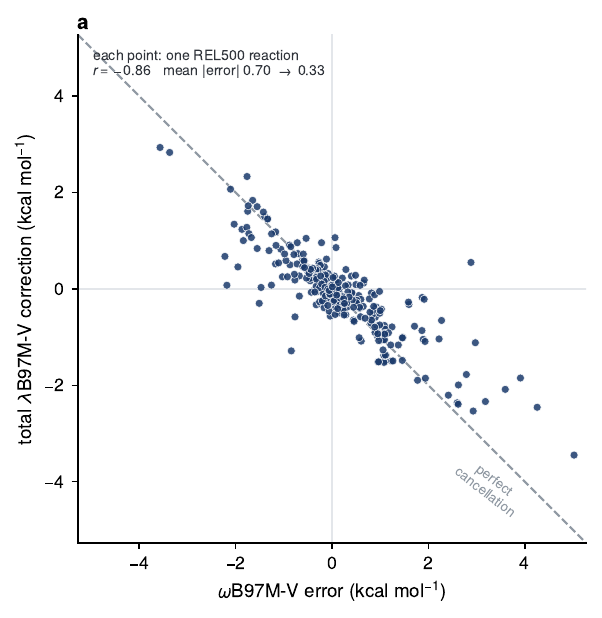}\hfill
\includegraphics[width=0.47\textwidth]{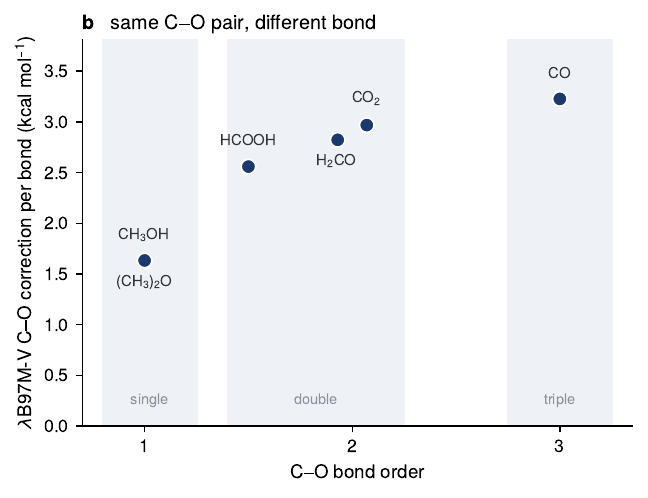}
\\[6pt]
\includegraphics[width=0.50\textwidth]{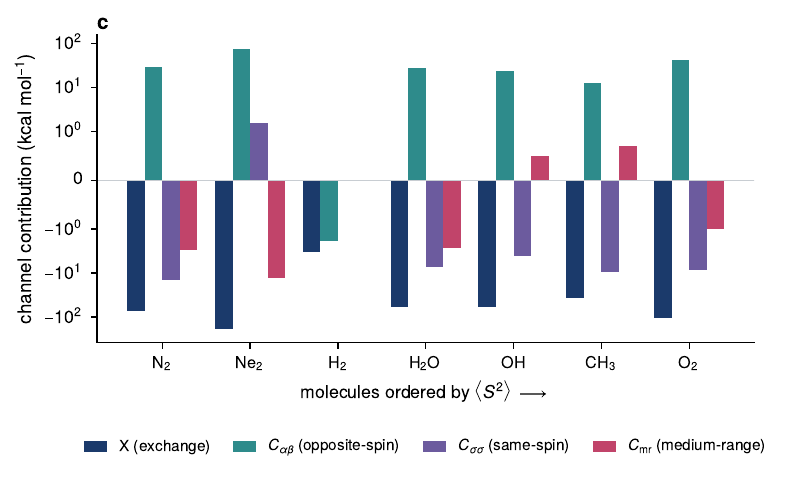}\hfill
\includegraphics[width=0.48\textwidth]{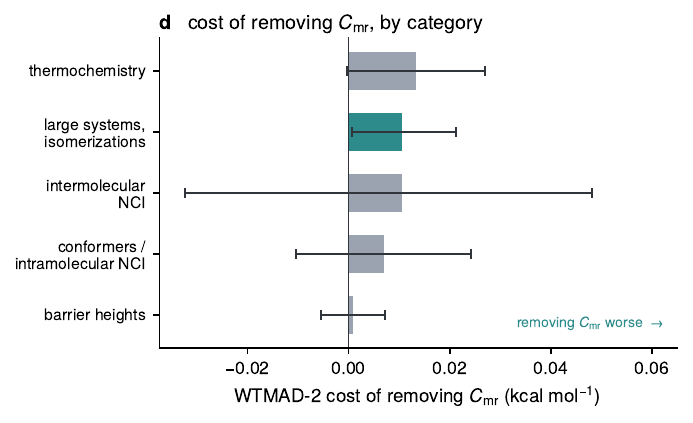}
\caption{\textbf{What the correction is made of.} \textbf{a}, Total LAMBDA correction, $\dASR\Ex$ and all four channels, to each reaction energy, one point per fitted REL500 training reaction, against the error of \wb{} evaluated on the same density, the density on which the model is fitted; points near the dashed line are reactions whose parent error the correction removes (Pearson $r=-0.86$, mean absolute error $\numtrRelWb\rightarrow\numtrRelLam$~\kcal). The reactions are training data, so the panel shows how the correction acts, not how it transfers. \textbf{b}, The C--O pair increment of the correction, per C--O bond, for molecules whose C--O bond is single (methanol, dimethyl ether), partial (formic acid), double (formaldehyde, CO$_2$) or triple (CO): the correction carried by one element pair varies with its bonding environment. \textbf{c}, Contribution of the exchange (X), opposite-spin ($C_{\alpha\beta}$), same-spin ($C_{\sigma\sigma}$) and medium-range correlation ($C_\mathrm{mr}$) channels to the correction energy of small molecules at equilibrium, ordered by $\langle S^2\rangle$, on a symmetric-logarithmic scale; for the single electron pair of H$_2$ only X and $C_{\alpha\beta}$ are non-zero. \textbf{d}, WTMAD-2 cost of removing $C_\mathrm{mr}$, refit without the channel against \lamb{}, by GMTKN55 category, with paired 95\% intervals: teal, interval above zero; gray, containing zero.}
\label{fig:channels}
\end{figure*}

The largest GMTKN55 loss, BSR36, the bond separation energies of alkanes, is systematic: all \numbsrN{} reaction energies err with the same sign, by about \numbsrPerBondLam~\kcal{} per separated C--C bond, so the error grows with the size of the alkane, and the mean signed error changes from \numbsrMSEWb~\kcal{} for \wb{} to \numbsrMSELam~\kcal. It comes from the element-pair blocks, mainly the H--H block: on the same densities, a refit without element-pair blocks and single-atom blocks lowers the BSR36 mean absolute deviation from \nummadSubBSRLam{} to \numbsrMADGlobal~\kcal. Every BSR36 reaction energy is the energy of 5 to 18 ethane molecules minus those of the alkane and of 4 to 22 methane molecules, so a small bias in the corrections of methane and ethane relative to larger alkanes is amplified in this subset. The training reactions that contain methane and ethane are kept under the same-reaction rule. Without them, and without the other training reactions that contain a GMTKN55 molecule of more than two atoms, that is under the molecule-disjoint rule, the refitted model has a BSR36 mean absolute deviation of \numbsrMADMolDisj~\kcal, below the \nummadSubBSRWb~\kcal{} of \wb{}. Removing only the \numctlBsrRemoved{} training reactions that contain methane or ethane at the geometries of GMTKN55 and refitting otherwise unchanged gives \numctlBsrMAD~\kcal{} on BSR36 and a WTMAD-2 of \numctlBsrWT~\kcal{} (both refits on the base training data, Methods), which locates the source of the error. The BSR36 error therefore comes from the training reactions that contain these small alkanes, to which the element-pair blocks are fitted, not from the form of the correction, and removing these reactions removes it (Supplementary Section~S7).

\begin{figure*}[tbp]
\centering
\includegraphics[width=\textwidth]{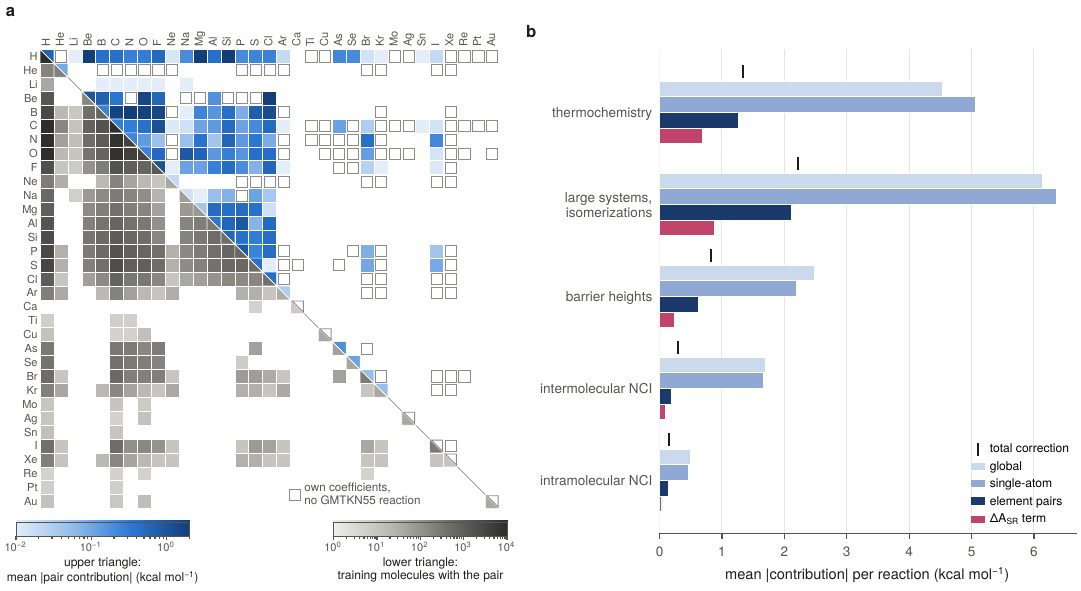}
\caption{\textbf{Where the correction acts.} \textbf{a}, Element pairs with their own coefficients. Upper triangle, mean absolute contribution of the pair block to the GMTKN55 reaction energies that contain the pair, on a logarithmic color scale; lower triangle, number of training molecules that contain the pair; diagonal cells are split between the two. Open squares mark pairs with their own coefficients that occur in no GMTKN55 reaction; empty cells are pairs without own coefficients, which are folded onto the single-atom block. \textbf{b}, Mean absolute contribution per reaction of the global, single-atom and element-pair blocks and of the $\dASR$ term in each GMTKN55 category, and of the total correction, black marks. Contributions are defined in Supplementary Section~S15.8; the split between blocks is set partly by the regularizer, so it describes the fitted model rather than a unique attribution, and contributions of different blocks partly cancel.}
\label{fig:pairs}
\end{figure*}

\subsection*{Where the gain comes from}

\begin{figure*}[tbp]
\centering
\includegraphics[width=\textwidth]{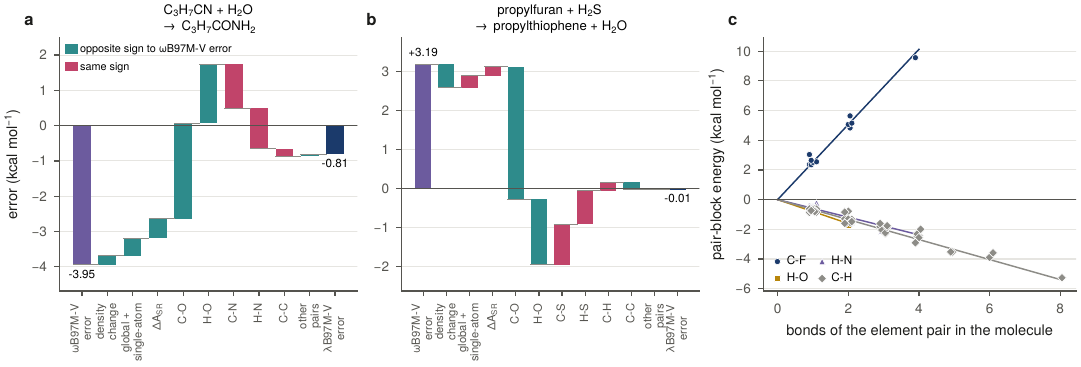}
\caption{\textbf{Reading the correction bond by bond.} \textbf{a},~\textbf{b}, Errors of two FH51 reaction energies of GMTKN55 for own-density \wb{} (left bar) and \lamb{} (right bar) and, between them, the steps that connect the two: the change of the parent energy from the self-consistent density of \wb{} to that of \lamb{}, the global and single-atom blocks, the short-range exchange term $\dASR$, each element-pair block contributing at least 0.1~\kcal{} and the remaining pair blocks. Each step is colored by its sign relative to the error of \wb{}: teal steps have the opposite sign and act against that error, red steps have the same sign; whether a single step lowers the absolute error depends on where the running total stands, which depends on the order of the steps. \textbf{c}, Contribution of the C--F, O--H, N--H and C--H pair blocks to the energy of W4-11 molecules against the number of bonds between the two elements in the molecule, from its structural formula; lines, the median contribution per bond times the number of bonds. Molecules whose count is ambiguous are omitted.}
\label{fig:bonds}
\end{figure*}

Since the correction of every reaction is a sum of element-tuple block contributions, the final model can be taken apart without refitting, as Figure~\ref{fig:elements}a shows: removing a block subtracts its contribution at the same coefficients and on the same densities. Without the element-pair blocks, which also carry the triples, WTMAD-2 rises from \numkoLam{} to \numkoNoPairs~\kcal, so they account for \numkoPairsPct\% of the gain over \wb{} on the same densities, \numkoNone~\kcal. They act together with the element-blind global and single-atom blocks: without these two, WTMAD-2 is \numkoNoBlind~\kcal, no better than \wb{}. The two element-blind blocks are removed together because they are large and of opposite sign. Removing the $\dASR$ term changes WTMAD-2 only to \numkoNoDasr~\kcal. Refits with every other setting unchanged confirm the role of the element pairs: refitted without them, the model is less accurate by \numablSinglesDelta~\kcal{} under the same-reaction rule and \numablSinglesDeltaMolDisj~\kcal{} under the molecule-disjoint rule, more than the statistical uncertainty \numablSinglesRulesText{} (Supplementary Section~S8). The refit without pairs, \numablSinglesWt~\kcal, is closer to \lamb{} than \lamb{} with its pair blocks removed, \numkoNoPairs~\kcal, because its global and single-atom blocks are refitted and take over part of what the pair blocks carry; removing a block measures what it carries in \lamb{}, refitting without it measures what the other blocks can recover, and the element pairs are needed for the rest. The gain requires the element labels, not only the added flexibility: when all element pairs share one pair block, the refit is no more accurate than the model without pairs, by \numctlBlindSRvsSingles{} and \numctlBlindMDvsSingles~\kcal{} under the two rules (both without triples, on the base training data), and \numctlBlindSRvsPairs~\kcal{} less accurate than with element-resolved pairs, a difference beyond the statistical uncertainty \numctlBlindRulesText. The trace of the hat matrix counts \numtrH{} effective parameters for \num{\numfitDtot} fitted coefficients, \numtrHPairs{} of them in the element-pair blocks (Supplementary Section~S9), and Figure~\ref{fig:elements}b compares them with those of \wb{} and Skala.

Removing the $C_\mathrm{mr}$ channel changes WTMAD-2 by \numrabNdcOffDelta~\kcal{} to \numrabNdcOffWt~\kcal{} (molecule-disjoint rule \numrabNdcOffDeltaMolDisj), a change within the statistical uncertainty [\numrabNdcOffLo, \numrabNdcOffHi], removing the REL500 training records by \numnorelDiff~\kcal{} (\numrabNoRelDeltaMolDisj), and dropping the uniform-gas constraint by \numrabUegOffDelta~\kcal{} (\numrabUegOffDeltaMolDisj), so the exact condition costs effectively no accuracy (Supplementary Section~S8). Over the REL500 training reactions the correction opposes the error of \wb{} and removes about half of it, as Figure~\ref{fig:channels}a shows; this describes how the correction acts on training data, not how it transfers. Within one element pair the correction varies with the bonding environment, and Figure~\ref{fig:channels}b shows the C--O increment growing from single to triple bonds. For H$_2$ only the exchange and opposite-spin channels contribute, as Figure~\ref{fig:channels}c shows. The small gain from $C_\mathrm{mr}$ comes at the price of slower convergence with the integration grid. Figure~\ref{fig:channels}d shows that it is spread over thermochemistry, large-system reaction energies, intermolecular interactions and conformers and is resolved from zero only for large-system reaction energies, and this pattern does not by itself establish a physical role: for the coefficients $\thk{3}$ of the third density iteration the contribution of $C_\mathrm{mr}$ grows by about 1.1~\kcal{} per net unpaired electron, so it acts in part as an energy shift between open- and closed-shell species, and its name refers to the regime of its windows. Figure~\ref{fig:pairs}a maps the mean contribution of every element pair to the GMTKN55 reaction energies, and Figure~\ref{fig:pairs}b shows that the block contributions partly cancel in every category.

\paragraph{Reading the correction bond by bond.} Since the correction energy is a sum of block contributions, its effect on a reaction energy can be traced to the bonds that the reaction forms and breaks. For the molecules of W4-11 the contribution of an element-pair block to the energy of a molecule is nearly proportional to the number of bonds between the two elements, as Figure~\ref{fig:bonds}c shows: the median per bond is \numbondCFMed~\kcal{} for C--F (\numbondCFLo{} to \numbondCFHi{} over \numbondCFN{} molecules), \numbondHOMed~\kcal{} for O--H (\numbondHOLo{} to \numbondHOHi, \numbondHON{} molecules), \numbondHNMed~\kcal{} for N--H (\numbondHNLo{} to \numbondHNHi, \numbondHNN{} molecules) and \numbondCHMed~\kcal{} for C--H (\numbondCHLo{} to \numbondCHHi, \numbondCHN{} molecules). The fit does not impose this additivity. A pair increment (equation~\eqref{eq:pairinc}) is appreciable only where the weighted densities of the two atoms overlap, which for a given element pair happens mainly at the bonds between them, and the overlap region of a bond between two given elements looks alike from one molecule to the next; where it does not, the increment changes, as for the C--O pair from single to triple bonds in Figure~\ref{fig:channels}b.

Figure~\ref{fig:bonds}a and~b show how these terms combine in two GMTKN55 reactions in which \lamb{} removes most of the error of \wb{}. In the hydration of butyronitrile to butanamide (FH51), \wb{} errs by \numexhydWb~\kcal{} and \lamb{} by \numexhydLam~\kcal. The propyl chain is a spectator: its C--C and C--H blocks contribute \numexhydCC{} and \numexhydCH~\kcal, because the same bonds with nearly the same overlap regions appear on both sides of the reaction. The correction comes from the bonds that change: the two O--H bonds of the water consumed contribute \numexhydHO~\kcal, close to minus twice the O--H increment above; the two N--H bonds formed \numexhydHN~\kcal, close to twice the N--H increment; the C=O bond formed \numexhydCO~\kcal; and the C$\equiv$N bond that becomes a C--N single bond \numexhydCN~\kcal. In the exchange of oxygen for sulfur between propylfuran and H$_2$S, \wb{} errs by \numexthioWb~\kcal{} and \lamb{} by \numexthioLam~\kcal. The two C--O bonds of the furan ring that are removed contribute \numexthioCO~\kcal{} and the two O--H bonds of the water formed \numexthioHO~\kcal. In both reactions the correction is the sum of terms attached to the bonds that the reaction changes, with values that the same blocks take in unrelated molecules, rather than a reaction-specific adjustment.

\subsection*{Self-consistency and density quality}

The coefficients are fitted at fixed electron densities, which a density iteration updates. Each model is fitted on the self-consistent densities of the model obtained at the iteration before it, and after three updates the final model is fitted on the densities $\rho^{(4)}$ of the fourth model in this sequence. The iteration is not fully converged: refitting the fourth model on $\rho^{(4)}$ changes its predicted training reaction energies by \numupTrain~\kcal, above the convergence threshold of \numupTrainThr~\kcal, and its REL500 validation energies by \numupRel{} against \numupRelThr~\kcal. The test energies nevertheless depend little on this: evaluating the final model on $\rho^{(4)}$, the densities on which it is fitted, instead of on its own changes WTMAD-2 by only \numscDiffAbs~\kcal{} and the median reaction energy by \numscMedAbsChange~\kcal{} (Supplementary Section~S6.1). The self-consistent field and the scored energies include low-density gates that the fit does not; on all \numgateOffN{} reactions they change WTMAD-2 from \numgateOffLam{} to \numgateOnLam~\kcal, as detailed in \meth{meth:scf}. The self-consistent field converged for all \numscfN{} molecular calculations that the \numhlN{} reactions require, \numscfNma{} of them in ma-def2-QZVP: \numscfNfirst{} in the main cycle and \numscfNretry{}, \numscfRetryText, after the retry cascade of Supplementary Section~S6.2.

\begin{figure*}[tbp]
\centering
\includegraphics[width=\textwidth]{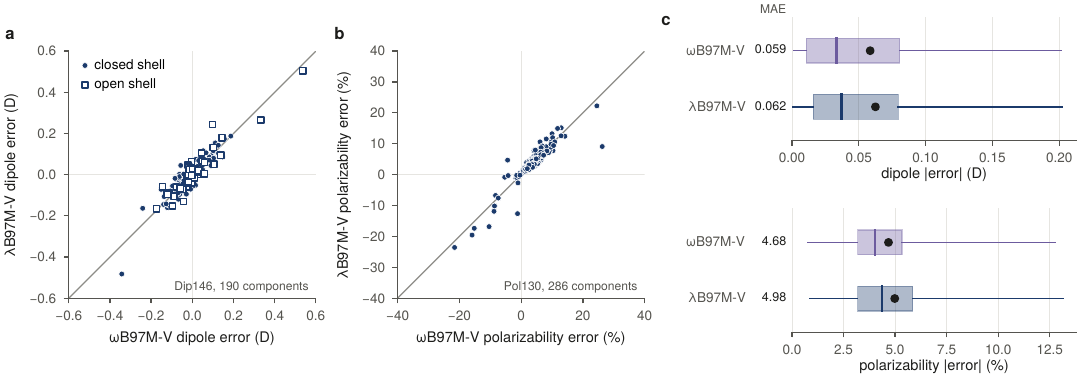}\\[4pt]
\includegraphics[width=\textwidth]{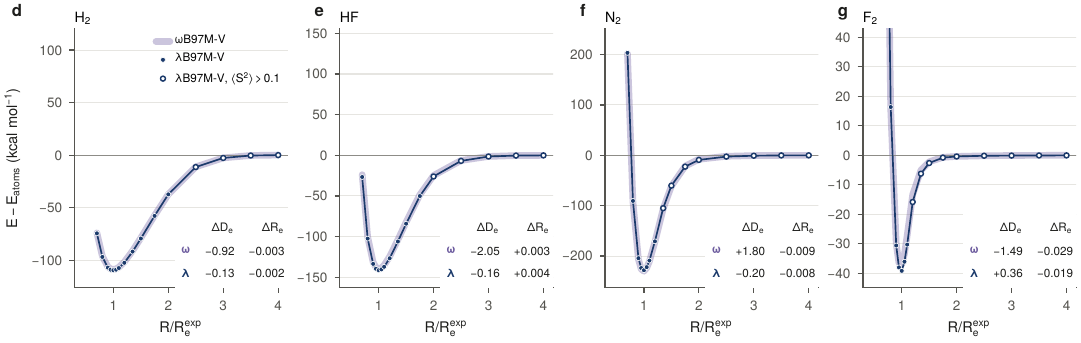}
\caption{\textbf{Density quality and bond dissociation.} \textbf{a}, Error of the self-consistent \lamb{} dipole moment against that of \wb{} for the \numdipN{} Dip146 components, relative to CCSD(T) complete-basis-set references, aug-pc-3 basis; filled circles closed shells, open squares open shells. \textbf{b}, Relative error of finite-field static polarizabilities of \lamb{} against that of \wb{} for the \numpolN{} Pol130 components on which both converge and our \wb{} reproduces the GSCDB values. \textbf{c}, Distributions of the absolute errors of \textbf{a} and \textbf{b}: boxes span the quartiles, the vertical line is the median, whiskers span the 2.5th to 97.5th percentiles, and the dot and the number on the left are the mean absolute error. \textbf{d}--\textbf{g}, Energy relative to the separated atoms against the bond length in units of the experimental equilibrium bond length, def2-QZVP, for \lamb{} (line and circles; open circles, spin-polarized solutions with $\langle S^2\rangle>0.1$) and \wb{} (wide band), each the lower solution of an outward and an inward sweep. Insets: error of the dissociation energy, $\Delta D_\mathrm e$ (\kcal, against W4-11), and of the equilibrium bond length, $\Delta R_\mathrm e$ (\AA, against experiment), for \wb{} ($\omega$) and \lamb{} ($\lambda$); details in Supplementary Section~S13.2.}
\label{fig:density}
\end{figure*}

Self-consistent dipole moments test the density directly, as Figure~\ref{fig:density}a shows. The \lamb{} self-consistent field converges for all \numdipN{} Dip146 components~\cite{hait2018dipoles}, with mean absolute errors of \numdipMAElam~D against \numdipMAEwb~D for \wb{}; the dipoles are \numdipAccText, \lamb{} changes them by \numdipMeanAbsChange~D on average, and it does not over-polarize (Supplementary Table~S19). Finite-field polarizabilities of Pol130~\cite{hait2018polar} have a mean relative absolute error of \numpolRelMAElam\% against \numpolRelMAEwb\% for \wb{}, and \numpolRelMAElamNoAlk\% against \numpolRelMAEwbNoAlk\% without Li- and Na-containing systems; Figure~\ref{fig:density}b and~c show these errors.

\subsection*{Geometries, bond dissociation and exact conditions}

Equilibrium structures were optimized for LMGB35, light main-group molecules with experimental bond lengths, and CCse21, semi-experimental structures of 21 molecules: accurate reference geometries within the elements that the training data cover, for molecules small enough for the finite-difference gradients that \lamb{} requires, with \wb{} optimized by the same route, as detailed in Supplementary Section~S13.1. The bond-length mean absolute error is \numgeoLMGBBondMAELam{} against \numgeoLMGBBondMAEWb~\AA{} for LMGB35 and \numgeoCCseBondMAELam{} against \numgeoCCseBondMAEWb~\AA{} for CCse21, with bond-angle errors of \numgeoCCseAngMAELam{} against \numgeoCCseAngMAEWb{} degrees; bond lengths enter no fit. Figure~\ref{fig:density}d--g shows the dissociation curves of H$_2$, HF, N$_2$ and F$_2$. They converge at every bond length from 0.7 to 4 times the experimental equilibrium value, the energy and the force are continuous through the onset of spin polarization, at \numdissCfLam{} times the equilibrium bond length of H$_2$ against \numdissCfWb{} for \wb{} (Supplementary Section~S13.2), and at four times the equilibrium bond length the energies are within \numdissAsymMaxLam~\kcal{} of the separated atoms, against \numdissAsymMaxWb~\kcal{} for \wb{}. The dissociation energies have a mean absolute error of \numdissMAELam{} against \numdissMAEWb~\kcal{} for \wb{}, at nearly unchanged equilibrium bond lengths, with mean absolute errors of \numdissReMAELam{} against \numdissReMAEWb~\AA{}; these molecules are GMTKN55 test molecules, so this repeats part of W4-11 on other geometries rather than adding an independent test.

The two exact conditions imposed in the fit, that the global correction vanishes for the uniform electron gas and that the same-spin correlation correction vanishes for a one-orbital spin density (see \meth{meth:constraints}), hold to rounding error, with a largest violation of $\numresConstraint$, also on all \numfitUnfolded{} unfolded same-spin blocks used by the self-consistent field (Supplementary Table~S18). Separated fragments dissociate to within \numsizeMaxLam~\kcal, the error of the hydrogen atom falls from \numoeHWb~\kcal{} for \wb{} to \numoeHLam~\kcal, and stretched H$_2^+$ shows that \lamb{} keeps the delocalization error of its parent, which the correction is not designed to remove (Supplementary Section~S11).

\section*{Discussion}
\lamb{} shows that a simple, chemically-motivated correction can substantially improve one of the most accurate hybrid functionals. A semilocal correction with an element-resolved parameterization, linear in its coefficients and fitted to about twenty thousand reaction and atomization energies, lowers the GMTKN55 error of \wb{} by about a quarter, \numhlRedPct\% under the same-reaction rule and \numhlRedPctMolDisj\% under the molecule-disjoint rule, and reaches a lower WTMAD-2 than the machine-learned Skala, \numhlLamSkala{} against \numfinSkala~\kcal{} under the fragment-level rule used for Skala, with far fewer effective parameters and training reactions. The gain is effectively not bought at the expense of other properties: the self-consistent density, dipole moments and polarizabilities stay close to those of the parent, bond lengths and angles are slightly more accurate, and the dissociation curves are smooth and reach the separated atoms.

Three features of the construction account for this. First, the element-pair blocks carry most of the gain, and an element-blind pair block of the same form is no more accurate than none, so the gain comes from the element labels rather than from added flexibility alone. Second, the correction is interpretable: since it is a sum of element-tuple block terms, its effect on a reaction energy can be traced to the bonds that the reaction changes, the element-pair terms behave as nearly transferable bond corrections, and the same reading traced the largest GMTKN55 error, on BSR36, to a group of training reactions whose removal corrects it. Third, the linear form makes fitting a regularized least-squares problem and exact conditions cheap to impose: they are linear equalities on the coefficients that hold at every density, here ensuring that the correction adds nothing to the parent for the uniform gas and adds no one-electron same-spin self-correlation, and absolute atomic energies fix the per-element constants that reaction energies cannot determine.

The correction transfers within the space of elements and element pairs that its training data cover, and where these data are thin, for example for the heavy-element bonds of HEAVYSB11, it stays close to \wb{} or falls behind it; training data for more elements and pairs are therefore the most direct route to further gains. Natural extensions include a form of the medium-range channel that converges as fast as the parent on the integration grid, analytic nuclear gradients, blocks that couple separated fragments to address the delocalization error inherited from the parent, and an optimized implementation. Since the correction is added to a parent functional, the same route can in principle be used to improve other functionals.

\section*{Methods}
\subsection*{Stockholder partition of the density}
\label{th:partition}

To construct the stockholder partition in equation~\eqref{eq:partitionR}, we use the Hirshfeld--Slater weights of Gill and co-workers~\cite{gill2025polyhedron,gill2025bounds}. For a molecule with nuclei at $\mathbf R_i$, of elements $A_i$, $i=1,\dots,N$, every element $A$ carries a fixed, spherical promolecular density of Slater type,
\begin{equation}
\rho^0_{A}(r)=\sum_{l=1}^{L_A}\frac{N_{Al}}{4\pi}\,\frac{(2\zeta_{Al})^{2n_{Al}+1}}{\Gamma(2n_{Al}+1)}\,r^{2n_{Al}-2}\,e^{-2\zeta_{Al}r},
\label{eq:promol}
\end{equation}
a sum over the $L_A$ occupied shells $l$ of the neutral, spin-averaged free atom, each normalized to its $N_{Al}$ electrons, with exponent $\zeta_{Al}>0$ and principal quantum number $n_{Al}$. The exponents are those of the STO-3G minimal basis~\cite{hehre1969sto,pritchard2019bse} up to xenon and are fitted to free-atom densities for the heavier elements; \meth{meth:partition} gives the details and Supplementary Section~S3.2 lists all shells. The stockholder weight of atom $i$ is~\cite{hirshfeld1977}
\begin{equation}
\begin{gathered}\Omega_i(\mathbf r)=\frac{\rho^0_{A_i}(|\mathbf r-\mathbf R_i|)}{\sum_{j=1}^N\rho^0_{A_j}(|\mathbf r-\mathbf R_j|)},\\ \sum_{i=1}^N\Omega_i(\mathbf r)=1,\qquad 0<\Omega_i(\mathbf r)<1,\end{gathered}
\label{eq:hirsh}
\end{equation}
and the atomic subdensities are
\begin{equation}
\rho_{i\sigma}(\mathbf r)=\Omega_i(\mathbf r)\,\rho_\sigma(\mathbf r),\qquad \rho_i=\rho_{i\alpha}+\rho_{i\beta} .
\label{eq:subdensity}
\end{equation}
Since the weights form a partition of unity, the subdensities sum exactly to the molecular density,
\begin{equation}
\rho_\sigma(\mathbf r)=\sum_{i=1}^N\rho_{i\sigma}(\mathbf r) .
\label{eq:rhosum}
\end{equation}
Numerator and denominator of equation~\eqref{eq:hirsh} are smooth, positive sums of radially decaying functions, so the weights vary gently through the regions where several promolecular densities are comparable; $\Omega_i\to1$ near $\mathbf R_i$, and $\Omega_i$ and $\nabla\Omega_i$ fall off exponentially into the regions dominated by the promolecular densities of other atoms. In the far field of a molecule the weight goes to the atoms with the most diffuse promolecular density. The subdensities are therefore localized around their nuclei and overlap in the bonding regions. Their gradients follow from the product rule,
\begin{equation}
\nabla\rho_{i\sigma}=\Omega_i\nabla\rho_\sigma+\rho_\sigma\nabla\Omega_i ,
\label{eq:gradproduct}
\end{equation}
which makes explicit how the interatomic boundaries enter gradient-dependent ingredients. The weights depend on the positions and elements of all nuclei but not on the density. A functional built from the subdensities is therefore an ordinary functional of the density for a fixed nuclear framework, with a functional derivative that contains no response of the partition.

\subsection*{Inclusion--exclusion expansion}
\label{th:pie}

For the inclusion--exclusion expansion in equation~\eqref{eq:pie}, the explicit single, pair and triple increments are
\begin{align}
F_i&=F[\rho_i],\nonumber\\
F_{ij}&=F[\rho_i+\rho_j]-F[\rho_i]-F[\rho_j],\label{eq:pieinc}\\
F_{ijk}&=F[\rho_i+\rho_j+\rho_k]-F[\rho_i+\rho_j]-F[\rho_i+\rho_k]\nonumber\\&\quad-F[\rho_j+\rho_k]+F[\rho_i]+F[\rho_j]+F[\rho_k].\nonumber
\end{align}
In general, for a set $I\subseteq\{1,\dots,N\}$ of atoms with $\Omega_I=\sum_{i\in I}\Omega_i$ and $\rho_{I\sigma}=\Omega_I\rho_\sigma$, the increment is the alternating sum over its subsets,
\begin{equation}
\Delta F_I=\sum_{J\subseteq I}(-1)^{|I|-|J|}F[\rho_J],
\label{eq:mobius}
\end{equation}
and the increments of all non-empty sets recover $F[\rho]$ exactly for any $F$, Proposition~1 in Supplementary Section~S15.2. For a semilocal $F$ an increment is the integral of an alternating sum taken point by point; it measures how far $F$ is from additive when the density is split between atoms and is not a pairwise exchange--correlation energy in the sense of interacting quantum atoms~\cite{blanco2005iqa}. Increments are local, bounded by the smallest weights of the set times quantities that decay with the density, Proposition~2 in Supplementary Section~S15.2 and Supplementary Proposition~S2, so pair and triple increments vanish as their atoms separate. Gill and co-workers use this structure as a numerical device, to evaluate a given functional with quadratures adapted to atomic, diatomic and triatomic domains~\cite{gill2025polyhedron,gill2025bounds}.

\subsection*{From the expansion of a functional to a chemically resolved correction}
\label{th:correction}

The features of the semilocal functional in equation~\eqref{eq:gform} are integrals of a fixed set of basis energy densities, $\bm\varphi[\rho]=\int\mathbf e(\mathbf d(\mathbf r))\,d\mathbf r$, where $\mathbf d(\mathbf r)$ denotes the meta-GGA electronic ingredients defined below. Evaluation on a subdensity $\rho_I$ uses the corresponding partitioned molecular ingredients, including the partitioned Pauli kinetic-energy densities and, for $C_\mathrm{mr}$, the iso-orbital indicator of the whole molecule.

We call a set $I$ of one, two or three atoms of the molecule an atom tuple, and the multiset of its elements, $\kappa(I)$, its element composition; the atom tuples $\{\mathrm O,\mathrm H_1\}$ and $\{\mathrm O,\mathrm H_2\}$ of water are different tuples with the same composition $\mathrm{OH}$. The increment of an atom tuple is evaluated with the coefficients $\bm\theta_{\kappa(I)}$ of its composition,
\begin{equation}
\begin{gathered}\Delta G_I=\sum_{J\subseteq I}(-1)^{|I|-|J|}\,G[\rho_J;\bm\theta_{\kappa(I)}]=\bm\theta_{\kappa(I)}\cdot\Delta\bm\varphi_I,\\
\Delta\bm\varphi_I=\sum_{J\subseteq I}(-1)^{|I|-|J|}\,\bm\varphi[\rho_J].\end{gathered}
\label{eq:tupleinc}
\end{equation}
Equation~\eqref{eq:tupleinc} generalizes the pair increment in equation~\eqref{eq:pairinc}. Since the same coefficients are applied to the entire tuple and to every subset in the alternating sum, each increment inherits the locality of its underlying semilocal expression: pair and triple increments vanish as their atoms separate, Proposition~2 in Supplementary Section~S15.2. The partitioned correction in equation~\eqref{eq:lambdaexp} is the sum of these increments over tuples of up to three atoms. If all compositions shared a single coefficient vector, this would be a truncated expansion of $G$. With composition-dependent coefficients, the exact reconstruction identity for a common functional no longer applies (Proposition~1 in Supplementary Section~S15.2). The correction is nevertheless an integral of a local energy density, obtained from the alternating sums of the basis energy densities over the subdensities of each tuple.

\subsection*{From atom tuples to element compositions}
\label{th:compositions}

Increments are computed for atom tuples, coefficients belong to element compositions, and the two are linked by collecting all tuples of the same composition. For a composition $t$,
\begin{equation}
\bm\Phi_t=\sum_{I:\,\kappa(I)=t}\Delta\bm\varphi_I ,\qquad E_\mathrm{tup}=\sum_t\bm\theta_t\cdot\bm\Phi_t ,
\label{eq:grouped}
\end{equation}
summed over the tuples of that composition that pass a numerical screen on their weights, described in Supplementary Section~S15.6. This grouping makes the correction invariant under permutations of equivalent atoms and allows the same coefficient vectors to describe molecules of different sizes.

Not every composition carries coefficients of its own. Three rules, set by the training data, assign them:
\begin{enumerate}
\item Single atoms of all elements share one coefficient vector $\bm\theta_1$, with $\bm\Phi_1=\sum_i\Delta\bm\varphi_i$, so the single-atom term depends on the element only through the subdensity of the atom, and element-specific coefficients enter through the pairs. A separate single-atom vector for each element would add as many coefficients per element as a pair block has, and part of each, a nearly constant energy per atom of that element, cancels in every reaction energy and would be fixed only by the atomic energies in the fit or, for elements without one, by the regularizer (see \meth{meth:atomic}).
\item An element pair $AB$ has its own coefficients $\bm\theta_{AB}$ if it occurs in at least five training molecules. Increments of rarer pairs are folded onto their two atoms with weight $\frac12$ each, and thus onto $\bm\theta_1$. Pairs that contain an element present in fewer than 100 training molecules keep their own coefficients but are shrunk strongly towards zero by the ridge described in \meth{meth:fitting}.
\item Triples carry no coefficients of their own: the increment of a triple of composition $ABC$ enters with the mean $\frac13(\bm\theta_{AB}+\bm\theta_{AC}+\bm\theta_{BC})$ of the coefficients of its pairs, which is equivalent to folding the triple feature onto its three pairs with weight $\frac13$.
\end{enumerate}
In addition, the basis is evaluated once on the whole density, $\Omega\equiv1$, with its own coefficients $\bm\theta_G$; this global term is the element-blind correction $G[\rho;\bm\theta_G]$ of equation~\eqref{eq:gform}. The rules map the free coefficients $\tilde{\bm\theta}$ linearly onto the coefficients of all compositions, $\bm\theta=M\tilde{\bm\theta}$, and the correction is
\begin{equation}
\begin{split}\Ecorr&=\bm\theta_G\cdot\bm\varphi_G+\bm\theta_1\cdot\big(\bm\Phi_1+\bm\Phi^\mathrm{fold}_1\big)\\&\quad+\sum_{t\in\mathcal P}\bm\theta_t\cdot\big(\bm\Phi_t+\bm\Phi^\mathrm{fold}_t\big)\equiv\bm\theta\cdot\bm\Phi,\end{split}
\label{eq:ecorr}
\end{equation}
where $\bm\varphi_G=\bm\varphi[\rho]$, $\mathcal P$ is the set of element pairs with their own coefficients and $\bm\Phi^\mathrm{fold}_t$ collects the features folded onto block $t$. The resulting correction has $2+|\mathcal P|$ independent coefficient vectors. The correction remains a continuous functional of the density at fixed nuclei, and the size consistency of the expansion for separated fragments carries over (Supplementary Table~S22). Truncated after triples, the expansion is no longer exact where many atoms share the density, for example in cavities, at cage centers and in the far field; Supplementary Section~S2 tests the truncation on molecular densities. Unlike the terms of fragment many-body expansions~\cite{richard2012gmbe,collins2015frag}, the increments are integrals over one molecular density, not energies of separate quantum systems.

\subsection*{The LAMBDA energy}
\label{th:energy}

The total energy in equation~\eqref{eq:energy} is a functional of the occupied Kohn--Sham orbitals $\phi_{a\sigma}$ of spin $\sigma\in\{\alpha,\beta\}$ through the spin densities $\rho_\sigma$, the kinetic-energy densities $\tau_\sigma=\frac12\sum_{a}|\nabla\phi_{a\sigma}|^2$ and the one-particle density matrices $D_\sigma$. The parent $\EWB$ is the complete \wb{} functional~\cite{mardirossian2016} with its published parameters, in which short-range exact exchange with fraction $0.15$ is separated from long-range exact exchange with fraction one at $\omega=0.3\,a_0^{-1}$; \meth{meth:parent} lists its components. The second term changes the fraction of short-range exact exchange,
\begin{equation}
\Ex=-\frac12\sum_\sigma\iint\frac{|D_\sigma(\mathbf r,\mathbf r')|^2\,\mathrm{erfc}(\omega|\mathbf r-\mathbf r'|)}{|\mathbf r-\mathbf r'|}\,d\mathbf r\,d\mathbf r',
\end{equation}
by a fitted scalar $\dASR$. The third is the chemically resolved correction~\eqref{eq:ecorr}, the integral of a local energy density,
\begin{equation}
\begin{split}\Ecorr=\int\mathcal E\big(&\rho_\sigma(\mathbf r),\nabla\rho_\sigma(\mathbf r),\tau_\sigma(\mathbf r);\\&\{\Omega_i(\mathbf r),\nabla\Omega_i(\mathbf r),A_i\}\big)\,d\mathbf r ,\end{split}
\label{eq:pointwise}
\end{equation}
that depends on the density at $\mathbf r$ as a meta-GGA does, and on the position and the elements through the weights $\Omega_i$. This additive construction follows the $\Delta$-learning principle~\cite{ramakrishnan2015delta,bogojeski2020deltadft}. The correction is evaluated using the semilocal Kohn--Sham ingredients and the fixed nuclear partition; the following sections specify its basis and constraints.

\subsection*{Ingredients}

All quantities entering the basis energy densities of an atom tuple $I$ are fields of the form $\Omega_Ig$, with $g$ a field of the molecule: the subdensities $\rho_{I\sigma}$, their gradients (equation~\eqref{eq:gradproduct} with $\Omega_I$ in place of $\Omega_i$), and the partitioned Pauli kinetic-energy densities $\Omega_I\tau_{P\sigma}$ with
\begin{equation}
\tau_{P\sigma}=\tau_\sigma-\tau^\mathrm W_\sigma,\qquad \tau^\mathrm W_\sigma=\frac{|\nabla\rho_\sigma|^2}{8\rho_\sigma}.
\end{equation}
From these fields we form the reduced gradient $s^2_{I\sigma}$, the variable $x_\sigma^2$ of B97~\cite{becke1997b97}, its bounded transform $x_u$, and iso-orbital indicators~\cite{sun2015scan},
\begin{gather}
s^2_{I\sigma}=\frac{|\nabla\rho_{I\sigma}|^2}{\rho_{I\sigma}^{8/3}},\qquad x_u(s^2;\gamma_c)=\frac{2\gamma_cs^2}{1+\gamma_cs^2}-1\in[-1,1),\label{eq:u}\\
\alpha_{I\sigma}=F_\delta\Big(\frac{\Omega_I\tau_{P\sigma}}{C_F\,\rho_{I\sigma}^{5/3}+\eta\,\Omega_I\tau^\mathrm W_\sigma}\Big),\notag\\
\alpha_{I}^{\alpha\beta}=F_\delta\Big(\frac{\Omega_I(\tau_{P\alpha}+\tau_{P\beta})}{C_F\,(\rho_{I\alpha}^{5/3}+\rho_{I\beta}^{5/3})}\Big),\notag\\
x_v(\alpha)=\frac{\alpha-1}{\alpha+1}\in[-1,1),\label{eq:v}
\end{gather}
where $C_F=\frac3{10}(6\pi^2)^{2/3}$ is the spin-resolved Thomas--Fermi constant, so that $C_F\rho_\sigma^{5/3}$ is the kinetic-energy density of a uniform gas of spin density $\rho_\sigma$. The regularizer $\eta=10^{-6}$ keeps the $\tau$-potential bounded as a spin density vanishes and $F_\delta$, $\delta=10^{-6}$, is a smooth floor (Supplementary Section~S15.3); the indicators remain one for a uniform gas and zero for one orbital per spin. The tuple indicators use the molecular Pauli density, so that the per-spin indicator is close to $\Omega_I^{-2/3}$ times that of the molecule and vanishes wherever the molecule is locally single-orbital; Supplementary Section~S15.3 discusses this choice.

\subsection*{Channels}

The basis $\mathbf e$ has four channels $c\in\{\mathrm X,\mathrm{Cab},\mathrm{Css},\mathrm{mr}\}$, exchange, opposite-spin and same-spin correlation (labeled $C_{\alpha\beta}$ and $C_{\sigma\sigma}$ in the figures) and the medium-range channel $C_\mathrm{mr}$, each a seed energy density multiplied by an enhancement factor expanded in Chebyshev polynomials $T_p$ of the first kind. The exchange seed is the local spin-density exchange $e_\mathrm X(\rho_{I\sigma})=C_x\rho_{I\sigma}^{4/3}$, $C_x=-\frac32(\frac3{4\pi})^{1/3}$, over the full range of the interaction. The correlation seeds are the opposite-spin and same-spin parts of the Perdew--Wang correlation energy~\cite{perdew1992pw92},
\begin{equation}
\begin{gathered}e_c^{\alpha\beta}=\rho_I\,\epsilon_c(\rho_{I\alpha},\rho_{I\beta})-\rho_{I\alpha}\,\epsilon_c(\rho_{I\alpha},0)-\rho_{I\beta}\,\epsilon_c(0,\rho_{I\beta}),\\ e_c^{\sigma\sigma}=\rho_{I\sigma}\,\epsilon_c(\rho_{I\sigma},0),\end{gathered}
\end{equation}
with $\rho_I=\rho_{I\alpha}+\rho_{I\beta}$ and $\epsilon_c$ the uniform-gas correlation energy per electron. With the basis $B_{pq}(x_u,x_v)=T_p(x_u)T_q(x_v)$, $0\le p,q\le6$, the features of an atom tuple $I$ are
\begin{align}
\varphi^\mathrm X_{I,pq}&=\sum_\sigma\int e_\mathrm X(\rho_{I\sigma})\,B_{pq}\big(x_u(s^2_{I\sigma};\gamma_\mathrm X),x_v(\alpha_{I\sigma})\big)\,d\mathbf r,\label{eq:fx}\\
\varphi^\mathrm{Cab}_{I,pq}&=\int e_c^{\alpha\beta}\,B_{pq}\big(x_u(\bar s^2_I;\gamma_\mathrm{Cab}),x_v(\alpha_I^{\alpha\beta})\big)\,d\mathbf r,\label{eq:fcab}\\
\varphi^\mathrm{Css}_{I,pq}&=\sum_\sigma\int e_c^{\sigma\sigma}\,B_{pq}\big(x_u(s^2_{I\sigma};\gamma_\mathrm{Css}),x_v(\alpha_{I\sigma})\big)\,d\mathbf r,\label{eq:fcss}
\end{align}
with $\bar s^2_I=\frac12(s^2_{I\alpha}+s^2_{I\beta})$ and the damping constants of B97, $\gamma_\mathrm X=0.004$, $\gamma_\mathrm{Cab}=0.006$, $\gamma_\mathrm{Css}=0.2$. Each channel is an enhancement-factor functional of the B97M type~\cite{becke1997b97,mardirossian2015b97mv} with 49 coefficients.

The fourth channel, $C_\mathrm{mr}$, multiplies a positive exchange-like seed by three sigmoid windows of an iso-orbital variable $z$ of the whole molecular density and by Chebyshev polynomials of the reduced gradient,
\begin{gather}
\varphi^\mathrm{mr}_{I,hp}=\int\eta_h(z)\,|C_x|\,\rho_I^{4/3}\,T_p\big(x_u(\bar s^2_I;\gamma_\mathrm{mr})\big)\,d\mathbf r,\label{eq:fndc}\\ h=1,2,3,\quad 0\le p\le4,\notag\\
\eta_h(z)=\frac1{1+e^{-k_\mathrm w(z-z_h)}},\qquad z=\tfrac12\Big(\alpha_\mathrm{iso}+\sqrt{\alpha_\mathrm{iso}^2+\epsilon_z}\Big),\notag\\ \alpha_\mathrm{iso}=\frac{\tau_{P\alpha}+\tau_{P\beta}}{C_F\,(\rho_\alpha^{5/3}+\rho_\beta^{5/3})},\label{eq:z}
\end{gather}
with $z_h=1,2,3$, $k_\mathrm w=10$, $\epsilon_z=10^{-10}$ and $\gamma_\mathrm{mr}=0.004$. The variable $z$, a smooth non-negative spin-summed indicator of the whole molecule, is one for a uniform gas of any polarization and zero for one orbital per spin, and the window $\eta_h$ switches on where the Pauli kinetic-energy density exceeds $z_h$ times its uniform-gas value, in regions of weak bonding and density overlap~\cite{sun2015scan}; the channel is not a model of static correlation, as discussed in Supplementary Section~S15.3. Each coefficient vector $\bm\theta_t$, $\bm\theta_1$ and $\bm\theta_G$ thus has $3\times49+15=162$ components, in four channel blocks $\bm\theta_{t,c}$. With the training data of this work $\mathcal P$ contains \numfitPairs{} pairs, \numfitRarePairs{} of which contain one of \numfitRareEl{} rare elements, so the model has $(2+|\mathcal P|)\times162=\num{\numfitD}$ coefficients and the scalar $\dASR$.

\subsection*{Exact constraints}
\label{meth:constraints}

Two exact conditions are imposed as hard linear equalities $C\tilde{\bm\theta}=\mathbf 0$ on the free coefficients, not as penalties or soft targets. The first is the uniform electron gas. For the whole density of a uniform gas of any spin polarization, $x_u=-1$ and $x_v=0$ in every channel and $z=z_\mathrm{UEG}=\frac12(1+\sqrt{1+\epsilon_z})$, so the enhancement factor of the global block of each channel is there a fixed linear function of its coefficients. Setting it to zero gives one equality for each of the four global blocks,
\begin{equation}
\begin{gathered}\sum_{pq}T_p(-1)\,T_q(0)\,\theta_{G,c,pq}=0\quad(c=\mathrm X,\mathrm{Cab},\mathrm{Css}),\\ \sum_{hp}\eta_h(z_\mathrm{UEG})\,T_p(-1)\,\theta_{G,\mathrm{mr},hp}=0 ,\end{gathered}
\label{eq:cueg}
\end{equation}
and the global block of $\Ecorr$ vanishes identically for every uniform gas. The partitioned blocks have no uniform-gas limit to impose, because a uniform gas has no nuclei and therefore no atomic weights. The second condition is freedom from one-electron self-correlation. For any density of one orbital per spin, $\tau_{P\sigma}=0$ and hence $x_v=-1$ in every block, where $T_q(-1)=(-1)^q$, so the same-spin enhancement vanishes for every value of $x_u$ if and only if
\begin{equation}
\sum_{q=0}^6(-1)^q\,\theta_{t,\mathrm{Css},pq}=0,\qquad p=0,\dots,6,
\label{eq:csc}
\end{equation}
seven equalities for every free same-spin block $t$: the global block, the pooled single-atom block and every element-pair block. The opposite-spin channel needs no constraint, because its seed vanishes identically for a fully polarized density. These equalities are imposed in every fit of this work, and every block used by the self-consistent field, triples and folded blocks included, inherits them, because it is a fixed linear combination of free blocks of the same channel (Supplementary Section~S15.6). Since both conditions are properties of the coefficients and of the basis, not of the training densities, they hold identically at every density and in every cycle of the self-consistent field. They make the correction add nothing in these limits, so that \lamb{} behaves there as its parent, and they do not make the total functional exact: \wb{} itself is exact for the uniform gas in exchange and opposite-spin correlation but not in same-spin correlation, whose uniform-gas coefficient is 0.443, and its same-spin correlation does not vanish for one electron, which \lamb{} keeps; moreover $\dASR\Ex$ scales the short-range exchange of a uniform gas by $1+\dASR$, one-electron self-exchange is not constrained, and the $C_\mathrm{mr}$ windows suppress the one-electron contribution of that channel only to about $5\times10^{-5}$.

A third set of equalities keeps the self-consistent potential well behaved where one orbital per spin dominates. Equation~\eqref{eq:csc} makes the same-spin enhancement vanish at $x_v=-1$; on the global and pooled single-atom same-spin blocks, which act in every molecule, its slope there is also set to zero,
\begin{equation}
\sum_{q=0}^6(-1)^{q+1}q^2\,\theta_{t,\mathrm{Css},pq}=0,\qquad p=0,\dots,6,
\label{eq:cslope}
\end{equation}
using $T_q'(-1)=(-1)^{q+1}q^2$, so that these enhancements are quadratic in $x_v+1$ near the one-orbital limit. Their $\tau$-potential then vanishes in one-orbital regions, where the normalization of $\alpha_{I\sigma}$ by $C_F\rho_{I\sigma}^{5/3}$ would otherwise make it grow as the density decays, and the self-consistent field reaches the aufbau ground state also for atoms with one valence electron, for example lithium (Supplementary Section~S14). These equalities are a regularity condition of the parameterization rather than an exact constraint, and they leave one-electron energies unchanged. Element-pair blocks carry only the equalities~\eqref{eq:csc}.

\subsection*{Absolute atomic energies}
\label{meth:atomic}

Reaction energies conserve atoms, so any change of the coefficients that adds a constant energy per atom of each element leaves every reaction energy unchanged. Such directions exist in LAMBDA: the single-atom block, the constant modes of the pair blocks and $\dASR\Ex$ all contribute energies that are nearly proportional to the number of atoms of each element. Fitted to reaction energies alone, their combination is fixed only by the regularizer, and the correction can carry large per-element offsets of opposite sign in $\Ecorr$ and $\dASR\Ex$ that cancel in every balanced reaction but not in a total energy. The fit therefore includes absolute atomic energies as data: the \numancRows{} total energies of the atoms He to Ar of AE18 and of Ca, Zn and Kr of AE11, with non-relativistic all-electron references~\cite{liang2025gscdb}, enter the loss with a fixed total weight, a share $s$ of the mean weight of a GMTKN55 category (see \meth{meth:fitting}). They determine the per-element constants without competing with reaction energies for the other directions, and they are the only total energies in the fit.

\subsection*{Self-consistency and formal status}

Since the weights do not depend on the density, $\mathcal E$ is an ordinary meta-GGA energy density at every point with an analytic potential (Supplementary Section~S15.4), and the self-consistent field uses the same pooled, folded and constrained coefficients and the same screening as the fit. Let $\rho_m(\bm\theta)$ be a self-consistent solution for molecule $m$ and $E_m(\bm\theta)$ the energy there. Since $E_m$ is stationary with respect to the orbitals, the Hellmann--Feynman theorem gives
\begin{equation}
\frac{\partial E_m}{\partial\bm\theta}=\bm\Phi[\rho_m(\bm\theta)],\qquad \frac{\partial E_m}{\partial\dASR}=\Ex[\rho_m(\bm\theta)] ,
\label{eq:hf}
\end{equation}
so the features on the self-consistent density are the exact parameter gradients of the self-consistent energy. The same argument holds for any perturbation that leaves the nuclei and hence the partition unchanged, for example a uniform electric field, and makes dipole moments the field derivatives of the energy; nuclear derivatives contain additional terms $\partial\Omega_i/\partial\mathbf R_j$. LAMBDA is fitted by a fixed-point iteration between fits at frozen densities and self-consistent field calculations (see \meth{meth:iteration}).

Supplementary Table~S22 summarizes the exact conditions, among them the loss of universality: a nucleus and an equal point charge at the same position give different energies. Supplementary Section~S15.4 and Supplementary Section~S2 give the arguments.

\subsection*{Data}
\label{sec:datasets}

Table~\ref{tab:data} summarizes the training, validation and test data, Supplementary Section~S15.5 gives the selection and screening rules, and Supplementary Section~S4 lists every subset.

\paragraph{Training.} The training data are reactions of GSCDB137~\cite{liang2025gscdb} with coupled-cluster or better references from subsets other than the GMTKN55 subsets: the \numdsGscdbTrainFile{} reactions of the GSCDB training split of \numdsGscdbTrainFileSubsets{} subsets, \numdsGscdbAug{} further reactions of \numdsGscdbAugSubsets{} subsets and \numdsHeavyBefore{} reactions of \numdsHeavySubsets{} subsets with heavier elements. A training reaction is removed if it matches a GMTKN55 reaction under any name: its molecules correspond one to one to those of the GMTKN55 reaction, with the same elements, charge and spin multiplicity and every interatomic distance, sorted per element pair, within 0.3~\AA{}, and its stoichiometric coefficients are those of the GMTKN55 reaction up to an overall sign and factor. This same-reaction rule removes \numdsRemovedTotal{} reactions from \numdsRemovedSubsets{} subsets and keeps reactions that only share a molecule with GMTKN55. The stricter molecule-disjoint rule removes, in addition, every training reaction that contains a molecule of more than two atoms matching a GMTKN55 molecule in the same sense within $10^{-3}$~\AA{}, that is, every reuse of a GMTKN55 molecular calculation; atoms and diatomics are not matched. It removes a further \numcovMdRemoved{} of the \numfitN{} fitted energies (\numcovMdRemovedPct\%). The fragment-level rule used for the machine-learned Skala~\cite{luise2025skala} removes, in addition, every training molecule of more than two atoms that contains a covalent fragment whose bond graph is that of a GMTKN55 fragment, and every non-covalent training reaction whose molecules have the bond graphs of the molecules of a GMTKN55 reaction; it removes \numfitSkalaRemoved{} of the \numfitN{} fitted energies (Supplementary Section~S8). Under each stricter rule the functional is refitted on the remaining data with the same recipe and hyper-parameters; the same-reaction and molecule-disjoint rules are reported throughout, and the fragment-level rule for the GMTKN55 accuracy. Only GSCDB reactions whose molecules all have fewer than 30 atoms are used. Removing every GMTKN55 reaction from GSCDB leaves gaps in the training and validation data, most notably relative conformer and isomer energies of medium-sized molecules. To fill them we assembled REL500, relative conformer and isomer energies with CCSD(T)-quality references from MPCONF196~\cite{rezac2018mpconf}, ACONFL~\cite{aconfl2022}, Drug20~\cite{drug20}, OSOS~\cite{osos} and ISOC7~\cite{isoc7}, screened against every GMTKN55 species and split by family into \numdsRelTrain{} training records in \numdsRelTrainFamilies{} families and \numdsRelVal{} validation records in \numdsRelValFamilies{} families, with molecules of up to \numdsTrainMaxAtoms{} atoms. Finally, total atomization energies with W1-F12 references extend the thermochemistry of the training data, each entering as a reaction of the free atoms and the molecule: \numfitMSRRows{} of MSR-ACC/TAE25~\cite{msracc2025}, from the records whose bond graph matches no GMTKN55 molecule in any charge or spin state, without lithium compounds, and \numfitGdbRows{} of GDB9-W1-F12~\cite{karton2025gdb9}, from the molecules that contain no covalent fragment of more than two atoms whose bond graph is that of a GMTKN55 fragment. Since the exclusions also thin out halogen, chalcogen and pnictogen bonding, noble-gas and stacking contacts and the conformers of larger carbohydrates, the training data also contain external benchmark sets: the \numfitExtShGroups{} training complexes of SH250x10~\cite{kriz2022sh250}, ten-point dissociation curves of $\sigma$-hole complexes with CCSD(T)/CBS references, \numfitExtShRows{} interaction energies, \numfitExtNciaGroups{} complexes of NCIAtlas~\cite{rezac2020hb300spx,kriz2021r739,rezac2022d1200} with CCSD(T)/CBS references, \numfitExtNciaRows{} interaction energies, and \numfitExtMalRows{} conformer energies of $\alpha$-maltose from MALTOSE223~\cite{marianski2016maltose}, with DLPNO-CCSD(T)/CBS references. Of the MSR-ACC molecules, \numfitMSRRandRows{} are drawn at random; the other \numfitMSRRefillRows{} and the NCIAtlas complexes are chosen to restore the chemistry that the fragment-level rule removes: in a seeded random order, a candidate is taken if it adds to an element pair, triple, bonding environment or intermolecular contact of which this rule leaves fewer training molecules than the same-reaction rule, as long as that deficit remains (Supplementary Section~S8). The selection uses only the training data and the GMTKN55 structures, no GMTKN55 energy. Training and validation parts are fixed: \numdsExtShValGroups{} complexes of SH250x10, stratified by the $\sigma$-hole element, with \numdsExtShVal{} interaction energies, \numdsExtMalVal{} maltose conformer energies, \numdsGdbVal{} GDB9-W1-F12 molecules, and \numdsMSRRefillVal{} MSR-ACC molecules and \numdsExtNciaVal{} NCIAtlas interaction energies of unselected candidates are held out. The GSCDB reactions, the REL500 records and the randomly drawn MSR-ACC molecules alone, without the external sets, GDB9-W1-F12 and the support-restoring MSR-ACC molecules, form the base training data; the controls, the training-variance refits and the fit that provides the start densities of the test pass use them (Supplementary Section~S8). Every other fit of this work, ablations and refits under the stricter rules included, uses the final training data.

\paragraph{Training densities.} Each fit uses the self-consistent densities of the preceding iteration (see \meth{meth:iteration}). The final model is fitted on the densities $\rho^{(4)}$ of the GSCDB and REL500 training molecules, \numupKeysRhoFour{} of \numupKeys{} converged, and the \numfitMSRRandRows{} randomly drawn MSR-ACC molecules and their free atoms use self-consistent densities of the configuration of $\thk{4}$ refitted on $\rho^{(4)}$. A reaction is fitted only if all its molecules have a density, which with the data screen of \meth{meth:fitting} leaves \numfitNnoMSR{} fitted reactions, \numfitRel{} of them REL500 records, the \numfitExtRows{} energies of the external sets and the \numfitMSRRows{} MSR-ACC and \numfitGdbRows{} GDB9-W1-F12 atomization energies, \numfitN{} in total; the molecules of the external sets, the other MSR-ACC molecules and the GDB9-W1-F12 molecules use the self-consistent densities $\rho^{(4)}$ of $\thk{4}$, as the GSCDB molecules.

\paragraph{Validation.} The robust-loss width and the ridge strength of the final model are chosen on five grouped splits that each hold out whole GSCDB training subsets, about 15\% of the training reactions, and are checked on the family-disjoint REL500 validation set; the remaining fit options are selected on three random splits that each hold out 15\% of the reactions of every training subset (see \meth{meth:hyper}).

\paragraph{Test.} GMTKN55~\cite{goerigk2017} contains 1505 reactions in 55 subsets and the five categories of Table~\ref{tab:data}. We use the official references and the weighted mean absolute deviation
\begin{equation}
\begin{gathered}\mathrm{WTMAD\text{-}2}=\frac1{1505}\sum_{n=1}^{1505}w_{s(n)}\,|E^\mathrm{calc}_n-E^\mathrm{ref}_n|,\\ w_s=\frac{\mathrm{AVG}}{\langle|E^\mathrm{ref}|\rangle_s},\end{gathered}
\label{eq:wtmad}
\end{equation}
where $\langle|E^\mathrm{ref}|\rangle_s$ is the mean absolute reference energy of subset $s$ and $\mathrm{AVG}=\numAVGcomputed$~\kcal{} the mean of the 55 subset means. Following the protocol of Skala~\cite{luise2025skala}, every reaction of a subset that contains an anion is computed in ma-def2-QZVP~\cite{zheng2011ma} and all others in def2-QZVP~\cite{weigend2005def2}, as in the official protocol without counterpoise correction. \wb{} is evaluated in this work on its own self-consistent density with the same settings. Density quality is tested on the 190 dipole-moment components of 145 neutral molecules of Dip146~\cite{liang2025gscdb,hait2018dipoles}, with CCSD(T) complete-basis-set references, and the density response on the 296 static polarizability components of the 130 molecules of Pol130~\cite{liang2025gscdb,hait2018polar}. No GMTKN55 or Dip146 reaction or error and no polarizability enters the fit or the validation metrics; the only GMTKN55 quantities used in training are the subset sizes and weights $w_s$ that set the category shares of the reaction weights, and the molecule identities used to exclude training data.

\subsection*{Parent functional and exact-exchange term}
\label{meth:parent}

The parent $\EWB$ of equation~\eqref{eq:energy} comprises the noninteracting kinetic, nuclear-attraction and Coulomb energies, semilocal B97M-type short-range exchange with uniform-gas coefficient $0.85$, short-range exact exchange with fraction $c_{x,\mathrm{SR}}=0.15$ and long-range exact exchange with fraction one, separated at $\omega=0.3\,a_0^{-1}$, semilocal correlation, and VV10 non-local correlation, all with the published parameters~\cite{mardirossian2016,vydrov2010vv10}. The exchange-channel seed of $\Ecorr$ is full-range local exchange, while the semilocal exchange of \wb{} is short-range; in the long-range region the channel therefore adds a semilocal energy density, and its name describes its seed rather than its physical content. The term $\dASR\Ex$ changes the short-range exact-exchange fraction without a compensating semilocal term and is nearly collinear with the constant mode of the exchange channel, which the uniform-gas equality removes from the global block but which the partitioned exchange blocks with equal constant coefficients reproduce up to the truncation. $\dASR$ is therefore the fitted coefficient of a non-local feature, not a physically optimal exact-exchange fraction.

\subsection*{Promolecular densities}
\label{meth:partition}

A shell of equation~\eqref{eq:promol} collects the orbitals that share an exponent, and $n_{Al}$ is their principal quantum number. Up to xenon each exponent is that of the Slater function that the corresponding contracted STO-3G shell expands~\cite{hehre1969sto,pritchard2019bse}; for the 13 heavier elements without STO-3G basis the exponents are fitted to free-atom Hartree--Fock densities; Supplementary Section~S3.2 lists all shells of the 66 elements covered. For $N>1$ the weights obey $0<\Omega_i<1$; they are smooth except for cusps at the nuclei, where the Slater shells are not differentiable, and each depends on all nuclei through the denominator of equation~\eqref{eq:hirsh}. The promolecule is all-electron for every element, also where the molecular calculation uses effective core potentials. Only nuclei carry promolecular densities, so ghost atoms and point charges do not enter the partition.

\subsection*{Fitting}
\label{meth:fitting}

Let training reaction $n$ have stoichiometric coefficients $\nu_{nm}$ and reference energy $y_n$. At fixed densities $\rho_m$ its residual
\begin{equation}
\begin{split}\Delta_n=\sum_m\nu_{nm}\big(&\EWB[\rho_m]+\dASR\,\Ex[\rho_m]\\&+\tilde{\bm\theta}\cdot M^\top\bm\Phi[\rho_m]\big)-y_n\end{split}
\label{eq:residual}
\end{equation}
is affine in the free coefficients $\tilde{\bm\theta}$. The fitted coefficients minimize
\begin{equation}
\begin{gathered}\mathcal L=\sum_nW_n\,\varpi_n\,\Delta_n^2+\tilde{\bm\theta}^\top\Lambda\,\tilde{\bm\theta}+\lambda_A\,\dASR^2\\ \text{subject to}\qquad C\tilde{\bm\theta}=\mathbf 0 ,\end{gathered}
\label{eq:loss}
\end{equation}
where $C$ is the matrix of the equalities~\eqref{eq:cueg}, \eqref{eq:csc} and \eqref{eq:cslope} and the sum runs over the training reactions, the MSR-ACC atomization energies and the \numancRows{} atomic energies, whose residual is that of equation~\eqref{eq:residual} with the atom as the only species. The robustness factors $\varpi_n=(1+\Delta_n^2/\delta_H^2)^{-1/2}$ are those of iteratively reweighted least squares for a pseudo-Huber loss~\cite{huber1964} of width $\delta_H$; they are computed with the residuals of the previous pass for at most six passes with the ridge fixed at $\lambda_0=100$ and then held fixed, and $\delta_H=\infty$ means $\varpi_n=1$. Equation~\eqref{eq:loss} is a strictly convex quadratic program with a unique solution. It is solved exactly in the null space of $C$: with $Q$ an orthonormal basis of the row space of $C$, obtained by QR factorization block by block, $P=I-QQ^\top$ is the orthogonal projector onto that null space, and conjugate gradients are applied to $P(G+\Lambda)P\,\mathbf x=P\mathbf b$, where $G$ and $\mathbf b$ are the weighted normal-equation matrix and right-hand side, starting from $\mathbf x=\mathbf 0$. Every iterate and the solution therefore satisfy $C\tilde{\bm\theta}=\mathbf 0$ to rounding error, and the residual $\max|C\tilde{\bm\theta}|$ is recorded for every fit, as is the same residual on every block of the unfolded coefficients used by the self-consistent field. The constrained solve is used in every fit of this work, including every validation fit, every pseudo-Huber reweighting pass and every ablation. The weight of a GSCDB reaction of subset $s$ in category $K$ is $W_n=b_s\,P_K/Q_K$, renormalized to the original total. The base weight $b_s=\overline{\langle|E^\mathrm{ref}|\rangle}/\langle|E^\mathrm{ref}|\rangle_s$, normalized to mean one, applies the WTMAD-2 weighting to the training data. Each training subset is assigned to one of the five GMTKN55 categories by a fixed rule on its name (Supplementary Table~S6); $Q_K$ is the share of category $K$ in $\sum_nb_{s(n)}$ over the training reactions, and $P_K=\sum_{s\in K}n_sw_s/\sum_sn_sw_s$ is its share of the GMTKN55 normalization, computed from the subset sizes $n_s$ and weights $w_s$ of equation~\eqref{eq:wtmad}. In a category that contains REL500 records, these receive the fraction $f$ of the category weight, shared equally over sources, then families, then records. Each external set, SH250x10 in category 4 and MALTOSE223 in category 5, receives the fixed share \numfitExtShSharePct\% of the total training weight, the weight of an average training subset, shared equally over its complexes or conformers and then over their points; the other reactions of its category are scaled down by the same total, by factors \numfitExtScaleCatFour{} and \numfitExtScaleCatFive, so that every category total and the total weight are unchanged, and the external energies are left out of the category step and of the validation carving. The share is fixed and is not a selected hyper-parameter. The MSR-ACC atomization energies are weighted by the same rule as a training subset of category 1; the weights of all training reactions are then rescaled so that their total equals that of the fit without them, which keeps the strength of the ridge relative to the data, and they carry \numfitMSRSharePct\% of the training weight and \numfitMSRShareCatOnePct\% of that of category 1. After these steps each atomic energy receives the weight $s\,\bar W/n_\mathrm{AE}$, with $\bar W$ the total weight of all other training reactions divided by five, the mean category weight, and $n_\mathrm{AE}$ the number of atomic energies, so that together they carry the share $s=10^{-3}$ of one mean category; they are exempt from the pseudo-Huber factors, $\varpi_n=1$, and from the data screen below. Atoms of AE11 heavier than krypton are not used, because their def2 effective core potentials make their total energies incomparable with all-electron references. The ridge matrix $\Lambda$ is diagonal; the entry of a coefficient of channel $c$ in block type $g\in\{$global, singles, pairs$\}$ and composition $t$ is $\lambda_0\,\lambda_c\,m_{gc}\,\pi_t$, with the overall strength $\lambda_0$, channel constants $\lambda_\mathrm X=\lambda_\mathrm{mr}=2\times10^{-3}$ and $\lambda_\mathrm{Cab}=\lambda_\mathrm{Css}=2\times10^{-5}$ for energies in hartree, group multipliers $m_{gc}$ and $\pi_t=10^8$ for pairs with a rare element, one otherwise; $\lambda_A=10^{-4}\lambda_0$. Shrinking towards $\bm\theta=\mathbf0$ is shrinking towards \wb{}, so every exact condition of the parent is violated only as far as the data move the coefficients. Training reactions for which \wb{} errs by more than 50~\kcal{} are not fitted; their references cannot be reproduced with the basis sets and effective core potentials of the protocol. The final fit has \num{\numfitDtot} columns and \numfitN{} reactions, \numfitHuber{} of which are down-weighted by the pseudo-Huber factors, and a training mean absolute deviation (MAD) of \numfitTrainMAD~\kcal.

\subsection*{Hyper-parameter selection}
\label{meth:hyper}

The selection of the other fit options is described in Supplementary Section~S5. The robust-loss width and the overall ridge strength of the final model are chosen on the grid $\delta_H\in\{0.1,0.2,0.5,1\}$~\kcal{} $\times$ $\lambda_0\in\{1,3,10\}$ by grouped validation, which mimics the transfer to data sets not seen in training that GMTKN55 tests. Each of five splits, seeds 1 to 5, holds out whole GSCDB training subsets, drawn in random order until they contain at least 15\% of the training reactions; subsets with more than 20\% of the reactions are never held out, and the REL500 records, the MSR-ACC atomization energies and the external sets stay in every fit. The cell with the lowest validation MAD, the category-weighted MAD on the held-out subsets averaged over the five splits, is selected, provided that its REL500 validation MAD, the family-weighted MAD on the REL500 validation records averaged over the splits, does not exceed that of the reference setting $\delta_H=1$~\kcal{} and $\lambda_0=10$, the setting of the iteration fits; the final configuration fitted at this setting is the reference fit $\thref$. The selected cell, $\delta_H=0.1$~\kcal{} and $\lambda_0=1$, has a validation MAD of \numgridSelVal~\kcal{} against \numgridProdVal~\kcal{} for the reference setting, a paired difference over the five splits of \numgridSelValD~\kcal{} with a standard error of \numgridSelValSE~\kcal, and a REL500 validation MAD of \numgridSelRel{} against \numgridProdRel~\kcal. It lies at a corner of the grid. The validation fits include \numdsRemovedLate{} training reactions that the same-reaction rule of Supplementary Section~S15.5 removes from the training data of the final model. Repeated on the final training data, in which GDB9-W1-F12 enters the splits as a training subset, the rule would select $\delta_H=\numgridFinalBestdH$~\kcal{} and $\lambda_0=\numgridFinalBestRidge$, with a validation MAD of \numgridFinalBestVal{} against \numgridFinalSelVal~\kcal{} for the selected cell, the \numgridFinalSelRankWord{} of the \numgridFinalNCells{} cells, but a REL500 validation MAD of \numgridFinalBestRel{} against \numgridFinalSelRel~\kcal, the lowest of the grid; the selected cell is kept. The steepness $k_\mathrm w$ of the $C_\mathrm{mr}$ windows is tested with the same splits on the training data without the support-restoring MSR-ACC molecules, NCIAtlas and GDB9-W1-F12, at $\delta_H=0.1$~\kcal, jointly with $\lambda_0\in\{1,3,10\}$: among \numksN{} settings in which one or all three windows are made steeper or smoother, no setting has both a lower validation MAD and a REL500 validation MAD no higher than $k_\mathrm w=10$ at $\lambda_0=1$, which is kept (Supplementary Section~S5). Supplementary Section~S5 gives the selection and tie-breaking rules, Supplementary Table~S3 lists every fixed and selected value, and Supplementary Table~S9 the validation and GMTKN55 errors of every cell.

\subsection*{Density iteration}
\label{meth:iteration}

The iteration starts from self-consistent densities $\rho^{(0)}$ of a starting parameterization of the same form, which enters the final model only through these densities. For $k=0,1,2,3$, $\thk{k+1}$ is selected and fitted on the densities $\rho^{(k)}$, and for $k\le2$ $\rho^{(k+1)}$ is obtained by self-consistent field calculations with $\thk{k+1}$, warm-started from $\rho^{(k)}$; a fixed point of this iteration is a stationary point of the objective written with the self-consistent energies, as shown in Supplementary Section~S15.7, which also gives the stopping rule on predicted training and REL500 validation energies. The iteration has three density updates, ending with $\thk{4}$. The final model is fitted on the densities $\rho^{(4)}$ of $\thk{4}$ of all training and REL500 molecules, adding the MSR-ACC atomization energies, the slope equalities~\eqref{eq:cslope} and the grid selection of $\delta_H$ and $\lambda_0$. Its test densities are computed self-consistently with the final coefficients, each started from a converged density of the same molecule (Supplementary Section~S6.2), and enter no fit, selection or stopping decision. For \numscfNprev{} of the \numscfNreq{} test molecules, all those of UPU23 and C60ISO and 57 of eight other subsets, the energies of the final model are evaluated on the converged self-consistent densities of the same recipe fitted without the support-restoring MSR-ACC molecules, NCIAtlas and GDB9-W1-F12. Evaluating every test molecule on the densities of that fit changes WTMAD-2 by 0.002~\kcal, reaction energies by a median of 0.0003~\kcal{} and at most 0.18~\kcal, and the WTMAD-2 of every model of this work by at most 0.04~\kcal{} (Supplementary Section~S6.2).

\subsection*{Self-consistent field}
\label{meth:scf}

All calculations use PySCF~\cite{sun2020pyscf}, with GPU kernels~\cite{okuta2017cupy,wu2024gpu4pyscf} for the largest molecules, unrestricted orbitals for every molecule, PySCF integration grids of level 3 with Treutler radial grids~\cite{treutler1995} and Becke partitioning~\cite{becke1988multicenter}, the same grid for the self-consistent field and the features, and level 1 for VV10. Coulomb and exchange use density fitting with the def2-universal-jkfit basis~\cite{weigend2008jkfit}; for the largest test molecules they are computed integral-direct, and every molecule of a reaction then uses the same integral method. Each calculation starts from the converged \wb{} density or from the density of the preceding model; convergence is $10^{-8}~E_\mathrm h$ in the energy, and a calculation that does not converge is repeated with a large level shift and then with damping and ADIIS, the augmented direct inversion in the iterative subspace, a result being accepted only if its energy does not exceed that of the starting density (Supplementary Section~S6.2). The self-consistent field and the scored energies multiply the correction energy density by $g(\rho)=\rho^2/(\rho^2+\rho_c^2)$ of the total density, $\rho_c=10^{-4}\,a_0^{-3}$, and the spin-$\sigma$ parts of the exchange and same-spin channels in addition by $g(\rho_\sigma)$, in the features and in the potential alike; the gates remove numerically singular potentials where the density, or one spin density, is vanishingly small, and change reaction energies by a median of \numgateRxnMed~\kcal. The coefficients are fitted to features without the gates. On all \numgateOffN{} reactions, the gates change its WTMAD-2 from \numgateOffLam~\kcal{} without them to \numgateOnLam~\kcal, and from \numgateOffLamMolDisj{} to \numgateOnLamMolDisj~\kcal{} under the molecule-disjoint rule; the gated functional is the one whose self-consistent densities are reported. A refit to features with the total-density gate, which the training feature tables available for it contain, changes WTMAD-2, relative to \lamb{} refitted like it on the base training data, by \numctlGatedSRd~\kcal{} under the same-reaction rule and \numctlGatedMDd~\kcal{} under the molecule-disjoint rule (Supplementary Section~S8), so fitting without the gates moves the reported accuracy by a few hundredths of a \kcal. The correction energy accumulated in the self-consistent field agrees with $\bm\theta\cdot\bm\Phi$ evaluated independently on the converged density to about $10^{-10}~E_\mathrm h$, and the analytic potential agrees with finite differences, as detailed in Supplementary Section~S10.

\subsection*{Statistics}
\label{meth:statistics}

Intervals of WTMAD-2 differences come from 10\,000 paired bootstrap resamples of test reactions within each subset, seed 12345; the interval of the contribution of one subset resamples only its reactions. Since every refit on the same training data shares the training variance, paired differences are much more precise than the training variance of an absolute WTMAD-2 (Supplementary Section~S8). Training variance is estimated by refitting the final configuration on the base training data, on three training subsets that each omit a random 15\% of the reactions and on five bootstrap resamples of the training reactions; with three and five refits these estimates are indicative (Supplementary Section~S8).

\section*{Data and code availability}
All code and data will be made available through public repositories in the near future; until then, all information needed to reproduce the results is contained in the Supplementary Information.

\section*{Acknowledgements}
The authors thank the NCMAS and ANUMAS computational allocation schemes for access to the Gadi supercomputer at NCI and the Setonix supercomputer at the Pawsey Supercomputing Centre.
An award for computer time was provided by the U.S. Department of Energy's (DOE) Innovative and Novel Computational Impact on Theory and Experiment (INCITE) Program. This research used supporting resources at the Oak Ridge Leadership Computing Facility. The Oak Ridge Leadership Computing Facility at the Oak Ridge National Laboratory is supported by the Office of Science of the U.S. DOE under Contract No. DE-AC05-00OR22725.

\end{document}

%% file: macros.tex
\usepackage[T1]{fontenc}
\usepackage[utf8]{inputenc}
\usepackage{lmodern}
\usepackage{amsmath,amssymb,bm}
\usepackage{booktabs,longtable,tabularx,array,multirow}
\usepackage{graphicx}
\usepackage[dvipsnames,table]{xcolor}
\definecolor{lamshade}{RGB}{233,241,251}
\usepackage{siunitx}
\usepackage[margin=2.3cm]{geometry}
\usepackage{caption}
\usepackage[colorlinks=true,linkcolor=MidnightBlue,citecolor=MidnightBlue,urlcolor=MidnightBlue]{hyperref}
\usepackage{xurl}
\usepackage[numbers,sort&compress]{natbib}

\definecolor{plh}{RGB}{192,57,43}
\newwrite\plhfile
\immediate\openout\plhfile=\jobname.plh

\newcommand{\wb}{$\omega$B97M-V}
\newcommand{\lamb}{$\lambda$B97M-V}
\newcommand{\lambthree}{$\lambda_3$B97M-V}
\newcommand{\thk}[1]{\theta^{(#1)}}
\newcommand{\thref}{\theta_{\mathrm{ref}}}
\newcommand{\Ex}{E_x^{\mathrm{HF,SR}}}
\newcommand{\dASR}{\Delta A_{\mathrm{SR}}}
\newcommand{\kcal}{kcal\,mol$^{-1}$}
\newcommand{\Ecorr}{E_{\mathrm{LAMBDA}}}
\newcommand{\EWB}{E_{\omega\mathrm{B97M\text{-}V}}}


\input{numbers.tex}

\DeclareRobustCommand{\meth}[1]{`\nameref{#1}' in Methods}

%% file: numbers.tex
\newcommand{\numAVGcomputed}{57.8174}

\newcommand{\numablSinglesDelta}{+0.192}
\newcommand{\numablSinglesDeltaMolDisj}{+0.154}

\newcommand{\numablSinglesRulesText}{under both rules}
\newcommand{\numablSinglesWt}{2.581}

\newcommand{\numancRows}{20}

\newcommand{\numbondCFHi}{+3.04}
\newcommand{\numbondCFLo}{+2.35}
\newcommand{\numbondCFMed}{+2.53}
\newcommand{\numbondCFN}{11}
\newcommand{\numbondCHHi}{-0.39}
\newcommand{\numbondCHLo}{-0.86}
\newcommand{\numbondCHMed}{-0.67}
\newcommand{\numbondCHN}{42}
\newcommand{\numbondHNHi}{-0.22}
\newcommand{\numbondHNLo}{-0.79}
\newcommand{\numbondHNMed}{-0.59}
\newcommand{\numbondHNN}{17}
\newcommand{\numbondHOHi}{-0.56}
\newcommand{\numbondHOLo}{-0.90}
\newcommand{\numbondHOMed}{-0.81}
\newcommand{\numbondHON}{16}

\newcommand{\numbsrMADGlobal}{0.60}
\newcommand{\numbsrMADMolDisj}{0.30}

\newcommand{\numbsrMSELam}{+0.94}
\newcommand{\numbsrMSEWb}{-0.47}
\newcommand{\numbsrN}{36}

\newcommand{\numbsrPerBondLam}{0.11}

\newcommand{\numcovMdRemoved}{895}
\newcommand{\numcovMdRemovedPct}{5}

\newcommand{\numctlBlindMDvsSingles}{+0.06}

\newcommand{\numctlBlindRulesText}{under the same-reaction rule, while under the molecule-disjoint rule the difference is not resolved from zero}

\newcommand{\numctlBlindSRvsPairs}{+0.10}

\newcommand{\numctlBlindSRvsSingles}{+0.01}

\newcommand{\numctlBsrMAD}{0.18}

\newcommand{\numctlBsrRemoved}{47}
\newcommand{\numctlBsrWT}{2.40}

\newcommand{\numctlGatedMDd}{+0.02}

\newcommand{\numctlGatedSRd}{+0.01}

\newcommand{\numdipAccText}{as accurate within the interval}

\newcommand{\numdipMAElam}{0.0625}
\newcommand{\numdipMAEwb}{0.0585}

\newcommand{\numdipMeanAbsChange}{0.027}
\newcommand{\numdipN}{190}

\newcommand{\numdissAsymMaxLam}{0.17}
\newcommand{\numdissAsymMaxWb}{0.20}

\newcommand{\numdissCfLam}{2.035}

\newcommand{\numdissCfWb}{2.060}

\newcommand{\numdissMAELam}{0.21}
\newcommand{\numdissMAEWb}{1.57}

\newcommand{\numdissReMAELam}{0.008}
\newcommand{\numdissReMAEWb}{0.011}

\newcommand{\numdsExtMalVal}{44}
\newcommand{\numdsExtNciaVal}{526}

\newcommand{\numdsExtShVal}{490}
\newcommand{\numdsExtShValGroups}{49}
\newcommand{\numdsGdbVal}{300}
\newcommand{\numdsGscdbAug}{1337}
\newcommand{\numdsGscdbAugSubsets}{20}

\newcommand{\numdsGscdbTrainFile}{4197}
\newcommand{\numdsGscdbTrainFileSubsets}{69}

\newcommand{\numdsHeavyBefore}{376}
\newcommand{\numdsHeavySubsets}{12}
\newcommand{\numdsMSRRefillVal}{300}
\newcommand{\numdsRelTrain}{338}

\newcommand{\numdsRelTrainFamilies}{71}
\newcommand{\numdsRelVal}{92}

\newcommand{\numdsRelValFamilies}{13}

\newcommand{\numdsRemovedLate}{271}

\newcommand{\numdsRemovedSubsets}{50}
\newcommand{\numdsRemovedTotal}{553}

\newcommand{\numdsRouteAllBefore}{5910}
\newcommand{\numdsRouteAllRemoved}{553}
\newcommand{\numdsRouteAllSubsets}{89}
\newcommand{\numdsRouteAllUsed}{4560}

\newcommand{\numdsTestByCategoryFive}{291}
\newcommand{\numdsTestByCategoryFour}{304}
\newcommand{\numdsTestByCategoryOne}{473}
\newcommand{\numdsTestByCategoryThree}{194}
\newcommand{\numdsTestByCategoryTwo}{243}

\newcommand{\numdsTestMaxAtoms}{81}

\newcommand{\numdsTrainByCategoryFive}{578}
\newcommand{\numdsTrainByCategoryFour}{1347}
\newcommand{\numdsTrainByCategoryOne}{1996}
\newcommand{\numdsTrainByCategoryThree}{464}
\newcommand{\numdsTrainByCategoryTwo}{175}

\newcommand{\numdsTrainMaxAtoms}{57}

\newcommand{\numecdfFracBetter}{67}
\newcommand{\numecdfMedLam}{1.14}
\newcommand{\numecdfMedWb}{1.69}
\newcommand{\numecdfN}{1505}

\newcommand{\numexhydCC}{-0.21}
\newcommand{\numexhydCH}{+0.10}
\newcommand{\numexhydCN}{-1.25}
\newcommand{\numexhydCO}{+2.70}

\newcommand{\numexhydHN}{-1.15}
\newcommand{\numexhydHO}{+1.69}

\newcommand{\numexhydLam}{-0.81}

\newcommand{\numexhydWb}{-3.95}

\newcommand{\numexthioCO}{-3.40}

\newcommand{\numexthioHO}{-1.67}

\newcommand{\numexthioLam}{-0.01}

\newcommand{\numexthioWb}{+3.19}
\newcommand{\numextvalLamMal}{0.437}
\newcommand{\numextvalLamMalMolDisj}{0.421}
\newcommand{\numextvalLamSh}{0.186}
\newcommand{\numextvalLamShMolDisj}{0.194}
\newcommand{\numextvalWbMal}{0.469}
\newcommand{\numextvalWbSh}{0.390}

\newcommand{\numfinSkala}{2.813}

\newcommand{\numfitD}{40014}
\newcommand{\numfitDtot}{40015}

\newcommand{\numfitExtMalRows}{178}

\newcommand{\numfitExtNciaGroups}{283}
\newcommand{\numfitExtNciaRows}{2673}

\newcommand{\numfitExtRows}{4771}
\newcommand{\numfitExtScaleCatFive}{0.973}
\newcommand{\numfitExtScaleCatFour}{0.892}
\newcommand{\numfitExtShGroups}{192}
\newcommand{\numfitExtShRows}{1920}
\newcommand{\numfitExtShSharePct}{1.12}

\newcommand{\numfitGdbRows}{2923}
\newcommand{\numfitHuber}{12064}

\newcommand{\numfitHygiene}{15}
\newcommand{\numfitMSRRandRows}{3000}
\newcommand{\numfitMSRRefillRows}{4290}
\newcommand{\numfitMSRRows}{7290}

\newcommand{\numfitMSRShareCatOnePct}{7.1}
\newcommand{\numfitMSRSharePct}{0.38}
\newcommand{\numfitN}{19855}

\newcommand{\numfitNnoMSR}{4871}
\newcommand{\numfitNoDensity}{12}

\newcommand{\numfitPairs}{245}
\newcommand{\numfitRareEl}{34}
\newcommand{\numfitRarePairs}{36}
\newcommand{\numfitRel}{333}

\newcommand{\numfitSkalaRemoved}{1516}
\newcommand{\numfitTrainMAD}{0.754}

\newcommand{\numfitUnfolded}{1093}

\newcommand{\numgainTopList}{PCONF21, Amino20x4, RSE43, HAL59, MCONF}

\newcommand{\numgateOffLam}{2.417}
\newcommand{\numgateOffLamMolDisj}{2.429}
\newcommand{\numgateOffN}{1505}
\newcommand{\numgateOnLam}{2.389}
\newcommand{\numgateOnLamMolDisj}{2.393}
\newcommand{\numgateRxnMed}{0.04}

\newcommand{\numgeoCCseAngMAELam}{0.12}
\newcommand{\numgeoCCseAngMAEWb}{0.14}
\newcommand{\numgeoCCseBondMAELam}{0.0034}
\newcommand{\numgeoCCseBondMAEWb}{0.0040}

\newcommand{\numgeoLMGBBondMAELam}{0.0061}
\newcommand{\numgeoLMGBBondMAEWb}{0.0079}

\newcommand{\numgridFinalBestRel}{0.460}
\newcommand{\numgridFinalBestRidge}{3}
\newcommand{\numgridFinalBestVal}{0.4039}
\newcommand{\numgridFinalBestdH}{1}

\newcommand{\numgridFinalNCells}{12}

\newcommand{\numgridFinalSelRankWord}{ninth}
\newcommand{\numgridFinalSelRel}{0.417}
\newcommand{\numgridFinalSelVal}{0.4310}

\newcommand{\numgridProdRel}{0.446}
\newcommand{\numgridProdVal}{0.573}

\newcommand{\numgridSelRel}{0.405}
\newcommand{\numgridSelVal}{0.532}
\newcommand{\numgridSelValD}{-0.041}
\newcommand{\numgridSelValSE}{0.019}

\newcommand{\numhlLamCommon}{2.389}

\newcommand{\numhlLamMolDisj}{2.393}

\newcommand{\numhlLamSkala}{2.519}
\newcommand{\numhlLamSkalaHi}{2.671}
\newcommand{\numhlLamSkalaLo}{2.368}

\newcommand{\numhlN}{1505}

\newcommand{\numhlNoExt}{2.445}

\newcommand{\numhlNoExtMolDisj}{2.523}

\newcommand{\numhlNoExtN}{1500}

\newcommand{\numhlRed}{0.85}

\newcommand{\numhlRedPct}{26}
\newcommand{\numhlRedPctMolDisj}{26}
\newcommand{\numhlRedPctSkala}{22}

\newcommand{\numhlSkalaVsWbDiff}{-0.720}
\newcommand{\numhlSkalaVsWbHi}{-0.584}
\newcommand{\numhlSkalaVsWbLo}{-0.856}

\newcommand{\numhlWbCommon}{3.239}

\newcommand{\numkoLam}{2.39}
\newcommand{\numkoNoBlind}{3.17}
\newcommand{\numkoNoDasr}{2.42}

\newcommand{\numkoNoPairs}{3.03}

\newcommand{\numkoNone}{3.22}
\newcommand{\numkoPairsPct}{77}

\newcommand{\numksN}{11}

\newcommand{\numlockMAELam}{1.34}
\newcommand{\numlockMAEWb}{4.36}

\newcommand{\numlockN}{500}

\newcommand{\numlossCost}{0.132}

\newcommand{\numlossN}{10}
\newcommand{\numlossTopList}{BSR36, TAUT15, UPU23, CARBHB12}
\newcommand{\nummadSubBSRLam}{0.94}

\newcommand{\nummadSubBSRWb}{0.47}

\newcommand{\nummadSubWFourLam}{1.41}
\newcommand{\nummadSubWFourSkala}{1.50}
\newcommand{\nummadSubWFourWb}{2.13}

\newcommand{\numnorelDiff}{+0.180}

\newcommand{\numoeHLam}{+2.61}
\newcommand{\numoeHWb}{+3.38}

\newcommand{\numpolN}{286}

\newcommand{\numpolRelMAElam}{4.98}
\newcommand{\numpolRelMAElamNoAlk}{4.66}
\newcommand{\numpolRelMAEwb}{4.68}
\newcommand{\numpolRelMAEwbNoAlk}{4.46}

\newcommand{\numrabNdcOffDelta}{+0.043}
\newcommand{\numrabNdcOffDeltaMolDisj}{+0.035}
\newcommand{\numrabNdcOffHi}{+0.087}

\newcommand{\numrabNdcOffLo}{-0.008}

\newcommand{\numrabNdcOffWt}{2.432}

\newcommand{\numrabNoRelDeltaMolDisj}{+0.183}

\newcommand{\numrabUegOffDelta}{+0.020}
\newcommand{\numrabUegOffDeltaMolDisj}{+0.019}

\newcommand{\numresConstraint}{2\times10^{-16}}

\newcommand{\numscDiffAbs}{0.02}

\newcommand{\numscMedAbsChange}{0.05}

\newcommand{\numscfN}{2394}

\newcommand{\numscfNfirst}{2391}
\newcommand{\numscfNma}{336}

\newcommand{\numscfNprev}{90}
\newcommand{\numscfNreq}{2484}
\newcommand{\numscfNretry}{3}
\newcommand{\numscfRetryText}{the lithium atom (ALKBDE10, G21IP) and OF (W4-11)}
\newcommand{\numsizeMaxLam}{0.0004}

\newcommand{\numsubsetCommonN}{1505}
\newcommand{\numsubsetSigBetter}{33}
\newcommand{\numsubsetSigWorse}{3}

\newcommand{\numtrGscdbLam}{0.98}

\newcommand{\numtrGscdbN}{4518}

\newcommand{\numtrGscdbWb}{1.47}

\newcommand{\numtrH}{642}

\newcommand{\numtrHExtra}{1.0}

\newcommand{\numtrHGlobal}{53}

\newcommand{\numtrHPairs}{539}

\newcommand{\numtrHSingles}{49}

\newcommand{\numtrMADLam}{0.75}
\newcommand{\numtrMADLamMolDisj}{0.73}
\newcommand{\numtrMADWb}{3.00}
\newcommand{\numtrMADWbMolDisj}{3.04}
\newcommand{\numtrMsrLam}{1.16}

\newcommand{\numtrMsrN}{7290}

\newcommand{\numtrMsrWb}{5.29}

\newcommand{\numtrN}{19855}
\newcommand{\numtrNMolDisj}{18960}

\newcommand{\numtrPAELam}{5.74}

\newcommand{\numtrPAEN}{43}
\newcommand{\numtrPAEWb}{3.44}

\newcommand{\numtrRelLam}{0.33}

\newcommand{\numtrRelN}{333}

\newcommand{\numtrRelWb}{0.70}

\newcommand{\numtrSubN}{72}

\newcommand{\numtrSubWorse}{10}

\newcommand{\numtrValLam}{0.172}
\newcommand{\numtrValN}{2213}
\newcommand{\numtrValWb}{0.475}

\newcommand{\numupKeys}{7{,}393}
\newcommand{\numupKeysRhoFour}{7{,}367}

\newcommand{\numupRel}{0.057}

\newcommand{\numupRelThr}{0.044}

\newcommand{\numupTrain}{0.031}
\newcommand{\numupTrainThr}{0.017}

\newcommand{\numvalSplitN}{1131}

%% file: table_categories.tex
thermochemistry & 473 & 5.77 & 5.01 & 3.98 & 1.84 & 4.28 & 2.68 & 3.23 & 2.28 & \cellcolor{lamshade}\textbf{1.78} \\
large systems & 243 & 10.60 & 8.21 & 9.38 & \textbf{2.47} & 10.39 & 5.92 & 6.65 & 4.01 & \cellcolor{lamshade}2.87 \\
barrier heights & 194 & 15.41 & 13.90 & 7.18 & 3.51 & 8.46 & 3.77 & 4.22 & 3.13 & \cellcolor{lamshade}\textbf{2.51} \\
intermolecular NCI & 304 & 6.31 & 7.03 & 3.55 & 3.53 & 5.77 & 5.42 & 3.07 & 2.95 & \cellcolor{lamshade}\textbf{2.23} \\
intramolecular NCI & 291 & 8.08 & 5.86 & 5.94 & 3.46 & 5.73 & 7.55 & 3.68 & 4.54 & \cellcolor{lamshade}\textbf{3.06} \\
\midrule
all reactions & 1505 & 8.35 & 7.25 & 5.55 & 2.81 & 6.39 & 4.84 & 3.96 & 3.24 & \cellcolor{lamshade}\textbf{2.39} \\